\documentclass[12pt,letterpaper]{article}
\newcommand{\titletext}{What Do Daily AI Users Want?}
\newcommand{\subtitletext}{Wider Use and Human Control in Anthropic's Global Interviews}
\newcommand{\keywordtext}{artificial intelligence, delegation, human oversight, computational text analysis, public consultation}
\newcommand{\releaseversion}{2.7}
\newcommand{\releasemonth}{December 2026}
\newcommand{\fullname}{Oleg Smirnov}
\newcommand{\shortaffiliation}{Department of Political Science, Stony Brook University}
\newcommand{\emailaddress}{oleg.smirnov@stonybrook.edu}
\newcommand*{\codeurl}{}
\usepackage[margin=1.07in,top=1.02in,bottom=1in,headheight=23pt,headsep=14pt]{geometry}
\usepackage[T1]{fontenc}
\usepackage[utf8]{inputenc}
\usepackage{amsmath,mathpazo}
\usepackage[scaled=.90]{helvet}
\usepackage{booktabs,array,graphicx,xcolor,fancyhdr,titlesec}
\usepackage{microtype}
\usepackage[breaklinks=true]{hyperref}
\definecolor{ink}{HTML}{162F42}
\definecolor{green}{HTML}{00665F}
\definecolor{gray}{HTML}{455C69}

\hypersetup{colorlinks=true,urlcolor=green,linkcolor=green,pdftitle={\titletext},pdfauthor={}}
\newcommand{\runver}{Preprint\enspace / \enspace \releaseversion}
\renewcommand{\headrulewidth}{.35pt}
\renewcommand{\headrule}{\hbox to\headwidth{\color{green}\leaders\hrule height \headrulewidth\hfill}}
\titleformat{\section}{\color{ink}\Large\bfseries}{\thesection}{.6em}{}
\titleformat{\subsection}{\color{ink}\large\bfseries}{\thesubsection}{.65em}{}
\titlespacing*{\section}{0pt}{2ex plus .5ex}{1.2ex}
\titlespacing*{\subsection}{0pt}{1.6ex plus .3ex}{.7ex}
\newcommand{\heading}[1]{\par\addvspace{8pt}\noindent{\bfseries\color{ink}#1}\par\nobreak\noindent\ignorespaces}
\newcommand{\capline}[2]{\par\addvspace{10pt}\noindent{\sffamily\bfseries\color{green}#1}\quad{\bfseries\color{ink}#2}\par\nobreak\vspace{3pt}}
\newcommand{\nt}[1]{\par\nobreak\begingroup\fontsize{9.25}{12.0}\selectfont\color{gray}\raggedright\noindent #1\par\endgroup\smallskip}
\newcommand{\tbl}[4][9.4]{\begingroup\fontsize{#1}{11.35}\selectfont\centering\begin{tabular*}{\linewidth}{@{\extracolsep{\fill}}#2@{}}\toprule
#3\\\midrule#4 \bottomrule\end{tabular*}\par\endgroup}
\newcommand{\refx}[2]{\hyperlink{#1}{#2}}
\newcommand{\doi}[1]{\href{https://doi.org/#1}{doi:\nolinkurl{#1}}}
\newcommand{\entry}[2]{\par\begingroup\interlinepenalty=10000\hangindent=1.4em\hangafter=1\noindent\hypertarget{#1}{}#2\par\endgroup}
\newcommand{\lic}{\href{https://creativecommons.org/licenses/by/4.0/}{CC BY 4.0}}
\newcommand{\study}{\href{https://institute.anthropic.com/your-thoughts-on-ai/download/}{Your Thoughts on AI}}

\newcommand{\sectionbreakhint}{\par}
\newenvironment{exhibit}{\par\addvspace{10pt}\noindent\begin{minipage}{\linewidth}\setlength{\parskip}{2.5pt}}{\end{minipage}\par\smallskip}
\newcommand{\figaccess}[1]{}
\newcommand{\paperfigure}[4]{\begin{exhibit}
\capline{Figure #1}{#2}
\figaccess{#3}
\noindent\includegraphics[width=\linewidth]{#3.pdf}\par
\nt{#4}\end{exhibit}}
\newcommand{\bibliographyblock}{\par\phantomsection\addcontentsline{toc}{section}{References}\section*{References}}

\hypersetup{pdfauthor={\fullname},pdftitle={\titletext\space\subtitletext}}
\begin{document}
\pdfbookmark[0]{Article}{article}
\thispagestyle{plain}
\begin{center}
{\small\sffamily\bfseries\color{green}PREPRINT \releaseversion\enspace / \enspace DECEMBER 14, 2026 \enspace / \enspace NOT PEER REVIEWED}\\[1pt]
{\fontsize{25}{30}\selectfont\bfseries\color{ink}\titletext\par}
\vspace{2pt}
{\large\color{gray}\subtitletext\par}
\vspace{4pt}
{\normalsize\bfseries\color{ink}\fullname} \quad {\small \shortaffiliation}\\[1pt]
{\small\href{mailto:\emailaddress}{\emailaddress}\ifx\codeurl\empty\else\quad\href{\codeurl}{Replication files}\fi}
\\[\dimexpr14pt-\baselineskip\relax]
{\small\href{https://doi.org/10.5281/zenodo.25202739}{https://doi.org/10.5281/zenodo.25202739}}
\end{center}
\vspace{1pt}
\noindent\textbf{Abstract}\quad
What would people who already use artificial intelligence (AI) every day like to see it do next? In December 2026, Anthropic released 187,098 interviews from a study of Claude users in 180 countries. Of the 93,372 interviews in English, 4,153 indicated how often participants used AI. In 3,884 of these interviews, Anthropic also classified the changes participants wanted AI to help bring about. Daily users discussed expanding the use of AI almost twice as often as occasional users did (25.4\% compared with 13.2\%). Occasional users were considerably more likely to describe a supporting role for AI (33.7\% compared with 19.8\%). Frequent users fell between the two groups in both respects. What did these same participants want to preserve? Anthropic classified answers to this question for 283 daily users who discussed expanding the use of AI. One in five (59) cited human control as a reason to preserve an existing practice. The difference in emphasis between daily and occasional users was apparent even in their first replies, although it was smaller. The interviews were voluntary and the automated classifications lack independent human validation. For a public agency, the distinction matters. An applicant might welcome an AI assistant to help her appeal a denial of benefits and object just as strongly to having AI decide the appeal.\par
\smallskip
\noindent{\fontsize{9.55}{12}\selectfont\textit{Keywords}\enspace \keywordtext}\par

\section{Introduction}
Suppose a school district is considering making an artificial intelligence (AI) tutor available to every student. Which teachers would be most enthusiastic about this proposal? A reasonable guess is that the teachers who already use AI every day would be among its strongest supporters. Suppose now that the school district would also like the tutor to determine each student's final grade. Would we still expect the same teachers to be the most enthusiastic?

In the present paper, we examine two related questions. How does the frequency with which people use AI relate to what they would like AI to do? To what extent do the same people who discuss expanding the use of AI also express a desire to retain human control?

On December 10, 2026, Anthropic released 187,098 transcripts from its \emph{Your Thoughts on AI} interviews (\refx{data}{Anthropic, 2026c}). The full study included 490,074 Claude users in 180 countries. According to \refx{handa}{Handa et al. (2026)}, this may be the largest qualitative study ever conducted. One of the questions Claude asked participants was what they would like AI to help change about the way the world works.

We find a striking difference in the answers to this question. According to Anthropic's classifications, daily users brought up expanding the use of AI almost twice as often as occasional users did (25.4\% compared with 13.2\%). For occasional users, by far the more common of the two ideas we study was that AI should play a supporting role. About one in three occasional users brought up this idea, compared with one in five daily users. In both cases, the percentages for frequent users fell between those for occasional and daily users.

Suppose we had simply counted how often participants mentioned either idea. We would have found that 44\% of occasional users and 42\% of daily users did so. We would have missed the most interesting difference between the two groups. Among occasional users, keeping AI in a supporting role came up more than twice as often as expanding its use. Among daily users, expanding its use was the more common of the two ideas.

How much authority would people who want to expand the use of AI be willing to give it? One advantage of the interviews is that we can follow the same person from one question to the next. Claude asked participants what they would like to preserve about the way the world works. Among daily users who discussed wider use, we have Anthropic's classification of 283 answers to this question. One in five cited human control as a reason to preserve a practice. To return to our example, the same teachers who would like an AI tutor in every classroom could also insist on retaining control over grading.

The scale of Anthropic's study is particularly useful for our purposes. The interviewer did not routinely ask how often participants used AI. Of the 93,372 interviews in English, fewer than one in twenty provided enough information early in the interview for us to distinguish occasional, frequent and daily use. This still leaves us with 4,153 interviews, including 3,884 for which Anthropic classified the changes participants discussed.\footnote{A search of publicly indexed preprints on December 14, 2026, found no other study of this release linking reported frequency of AI use to wider adoption, prior review and human control.}

Anthropic made public both the transcripts and the classifications that Claude assigned to them (\refx{methods}{Anthropic, 2026a}). We can therefore examine the first reply to the question about change without using any of the information that preceded it. Even with this limited information, we find that daily users put relatively more emphasis on expanding the use of AI. As we show below, how we read the answers makes a considerable difference to the size of this association.

\section{Why retaining control can make AI more attractive}
Why might someone who is particularly interested in using AI also be concerned about retaining control over what it does? Consider again the teacher in our example. Suppose it takes her ten minutes to prepare a set of practice problems. With the help of AI, she can prepare the same assignment in two minutes. She saves eight minutes every time she gives an assignment.

Occasionally, however, the tutor gives the students a problem with an incorrect solution. The teacher then has to explain to the students why they were right and the tutor was wrong. Suppose that, on average, correcting these mistakes takes ten minutes per assignment. The teacher now spends a total of twelve minutes on an assignment she could have prepared herself in ten.

Now suppose it takes her one minute to check the problems before the students see them. If doing so cuts the time she expects to spend correcting mistakes in half, she spends two minutes preparing the problems, one minute checking them and five minutes correcting the remaining mistakes. She saves two minutes per assignment. Notice that we have changed neither the speed nor the accuracy of the tutor. Giving the teacher an opportunity to check its work is sufficient to make her want to use it. Section M of the online supplement gives the general conditions under which this result holds.

There is some experimental evidence for this argument. Observing an algorithm make mistakes can discourage people from relying on its forecasts (\refx{diet15}{Dietvorst et al., 2015}). Giving people an opportunity to modify a forecast, even slightly, can make them more willing to rely on it (\refx{diet18}{Dietvorst et al., 2018}). Interestingly, more experienced Claude Code users both approved actions automatically more often and interrupted the system more often (\refx{agents}{Anthropic, 2026b}).

The opportunity to intervene may be particularly valuable when a mistake is difficult to correct. Suppose an AI assistant gives us the wrong date for a doctor's appointment. We can call the office and check the date. Suppose instead that the assistant cancels the appointment without asking us. By the time we discover the mistake, someone else may have taken our place. In our analysis of 68,604 interviews, we find that accounts of unwanted actions are more closely associated with subsequent reservations about AI acting without review than are accounts of factual mistakes. This difference, too, depends in part on how we read the answers.

In a study of 289 US adults, \refx{wheel}{Wheeler et al. (2026)} found that people who had used AI for a particular task were more inclined to automate more of that task. At the same time, participants described decisions they wanted to make themselves. How much work people want to delegate depends in part on the task and how they expect to remain involved (\refx{shao}{Shao et al., 2025}, \refx{hassel}{Hasselwander, 2026}). Across six applications of AI, the benefits people expected were more closely related to their views about using AI than to their views about how it should be governed (\refx{osh}{O'Shaughnessy et al., 2023}).

For our purposes, it is useful to distinguish how widely AI is used, who reviews its work and who has the authority to make a decision. A teacher could be required to review every grade assigned by a computer and have no right to change any of them. A teacher who considers only appeals could have the authority to change every grade she reviews. Even the formal right to make a decision can be of limited value if someone else controls the information on which the decision is based (\refx{aghion}{Aghion \& Tirole, 1997}). Similar considerations apply to citizens' ability to understand, challenge and reverse administrative decisions (\refx{wuttke}{Wuttke et al., 2026}).

Of course, people who are enthusiastic about expanding the use of AI may already use it more often. Similarly, those who value human judgment may be particularly careful about checking AI's work. We observe each participant at one point in time. We can examine which of these ideas people express together, but we cannot determine how their views changed as they gained experience.

\section{Data and methods}
\subsection{How often did participants use AI?}
Between September 29 and October 7, 2026, Anthropic invited eligible users of Claude.ai and Claude Code to participate in an interview conducted by Claude. Participants could review their interviews before agreeing to make them public. We use all interviews identified as English in the first public release, following consent and Anthropic's screening of the interviews (\refx{methods}{Anthropic, 2026a}, \refx{data}{2026c}, \refx{handa}{Handa et al., 2026}). Each interview constitutes one observation.

Claude first asked participants how they had recently used AI, what experiences they remembered and how AI had made things better or worse. It then asked about their reservations, what they wanted AI to help change, what they wanted to preserve and what they wanted the developer to do. Claude could ask follow-up questions. Participants could also add anything else at the end.

To avoid using the same answers to measure both the frequency of AI use and participants' views about AI, we determine frequency using only what participants said before the question about reservations. We identified this question and found participant replies on both sides of it in 93,083 of the 93,372 English interviews.

For the sake of illustration, consider three statements we constructed to explain our coding rules. We classify \emph{I sometimes use AI} as occasional use, \emph{I use Claude regularly} as frequent use and \emph{I use it every weekday} as daily use. Occasional use includes rare use and daily use includes near-daily use. Someone who says \emph{regularly} could, of course, be using AI every day. We refer to the three groups as occasional, frequent and daily users for simplicity. We have no independent record of how often they used AI.

We identified 261 occasional, 2,294 frequent and 1,598 daily users. In 29 interviews we found conflicting descriptions. In the remaining 88,901 interviews we found too little information to determine how often participants used AI. It would be misleading to classify these participants as nonusers. We include their interviews in the analyses in Sections 5 and 6 whenever the information needed for those comparisons is available.

\begin{exhibit}
\capline{Table 1}{How many interviews could we use for each question?}
\tbl[10]{lrrrr}{Question & Occasional & Frequent & Daily & Total}{
Reported frequency of use & 261 & 2,294 & 1,598 & 4,153 \\
What reservations do you have? & 214 & 1,881 & 1,186 & 3,281 \\
What would you like to change? & 243 & 2,150 & 1,491 & 3,884 \\
What would you like to preserve? & 224 & 1,918 & 1,286 & 3,428 \\
What should the developer do? & 232 & 2,127 & 1,489 & 3,848 \\
}
\nt{The first row includes everyone whose description of AI use we could classify. The remaining rows count interviews for which Anthropic supplied a classification of the answer. Questions are paraphrased. The same interview can contribute to several rows.}
\end{exhibit}

\subsection{What did participants want AI to do?}
How do we compare the answers of a teacher who discusses grading with those of a physician who discusses the diagnosis of a disease? We begin with the categories that Anthropic developed using 19,100 interviews and refined by hand. For each question, Claude could select up to six categories, designate one as primary and identify more specific themes within each category (\refx{methods}{Anthropic, 2026a}).

Consider two possible answers to the question about what AI should help change. A teacher might suggest that all students have access to an AI tutor irrespective of their parents' income. Another might suggest having the tutor recommend exercises and leaving the choice to the teacher. The first answer illustrates what Anthropic calls \emph{Wider use of AI}. The second illustrates \emph{AI kept in a supporting role}. The same teacher could easily make both suggestions. We therefore record each idea separately, including cases in which Claude identified both.

We also examine whether participants expressed reservations about AI acting without human review and whether they mentioned human control as a reason for preserving a practice. If Claude identified only other themes in an answer, we count the theme of interest as absent. If Anthropic supplied no classification for the question, we exclude the interview from that particular analysis (Table 1). A teacher who discusses translating textbooks and says nothing about grading has told us very little about how she thinks grades should be assigned. This limitation would apply even if Claude classified every answer correctly.

\subsection{How do we compare the groups?}
Participants who talk at length about using AI have more opportunities to tell us how often they use it. They may also have more to say about what they want it to do. We therefore use linear regression to estimate the differences between the three groups taking into account the length of their early replies, the country associated with the interview and the kind of task they first described. Our measure of the task is approximate. About half of the initial replies did not match any of our task categories.

Throughout the paper, we report the observed percentages and express the adjusted differences in percentage points. For instance, if 25\% of daily users and 13\% of occasional users discuss the same idea, they differ by 12 percentage points. We then ask how much of this difference remains when we compare interviews similar in the three respects just described. We estimate a separate difference for each group relative to occasional users. We make no assumption about how far frequent users fall between the other two groups.

Claude had access to what participants had already said about their use of AI when it classified their subsequent answers. We therefore examine these answers in two additional ways. First, we use other interviews to learn which words and pairs of words predict how Claude classified an answer. We give this statistical model only the participant's reply to the question of interest. Second, we look for specific expressions such as those indicating that AI should be more widely available or should assist people. The model can recognize a wider variety of expressions, although it can also reproduce Claude's mistakes.

We examined the data before settling on the measures and used 10,000 interviews to develop the coding rules. Consequently, we consider the analysis exploratory. The supplement describes the rules, models and additional tests. The replication programs reproduce the analysis without calling a generative AI system. The declaration at the end of the article describes the use of AI in developing and running these programs.

\clearpage
\section{What would daily users like AI to help change?}
\subsection{Two very different answers to the same question}
Figure 1 presents the answers of 243 occasional, 2,150 frequent and 1,491 daily users to the question about what AI should help change. Among occasional users, keeping AI in a supporting role came up more than twice as often as expanding its use (33.7\% compared with 13.2\%). Among frequent users the percentages were much closer (24.4\% and 22.0\%, respectively). Among daily users, expanding the use of AI was the more common of the two ideas (25.4\% compared with 19.8\%).

\paperfigure{1}{What changes would participants like AI to help bring about?}{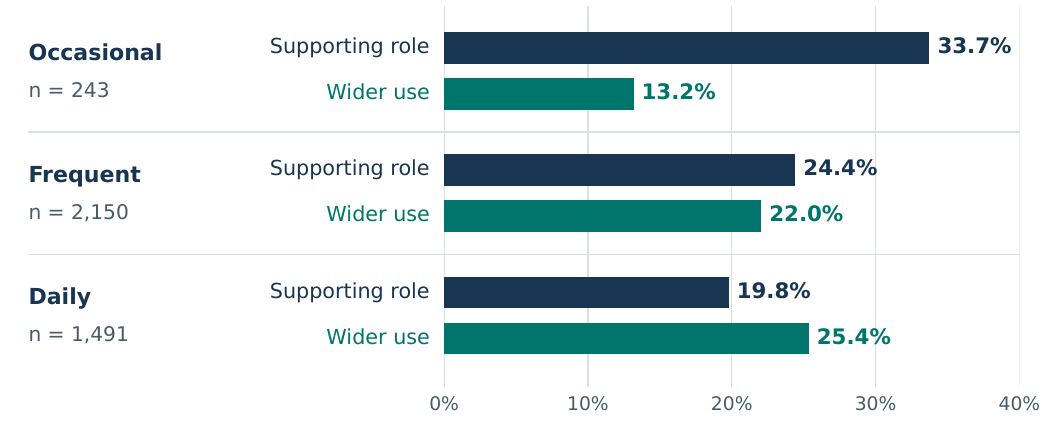}{Bars show the percentage of each group whose answers Anthropic classified under each theme. An answer could include both ideas or neither (Table S18). OpenAI's ChatGPT (GPT-6.3 Astra, Max effort) assisted with the Python code used to draw this figure in Matplotlib.}

How large is the difference in emphasis? Among occasional users, a supporting role led wider use by 20.6 percentage points. Among daily users, wider use led by 5.6 points. Using the unrounded percentages, the two groups differ by 26.1 percentage points in the relative frequency of the two ideas. Taking into account country, task and the length of early replies changes this estimate very little, to 26.6 points (Section N of the supplement).

Compared with occasional users, daily users were 12.54 percentage points more likely to discuss wider use and 14.05 points less likely to describe a supporting role after adjustment (Table 2). Both differences remain statistically significant after taking into account that we made eight comparisons between daily and occasional users (Tables S2a and S2b).

\begin{exhibit}
\capline{Table 2}{How did daily users differ from occasional users?}
\tbl[9.7]{lrrr}{Theme identified by Anthropic & Interviews & Difference & 95\% interval}{
Wider use of AI & 3,884 & $+12.54$ & $[7.59, 17.48]$ \\
A supporting role for AI & 3,884 & $-14.05$ & $[-20.42, -7.68]$ \\
Concern about acting without review & 3,281 & $+6.04$ & $[1.54, 10.54]$ \\
Human control as a reason to preserve a practice & 3,428 & $-0.71$ & $[-6.67, 5.26]$ \\
}
\nt{Differences are in percentage points after accounting for country, task and the length of early replies. A positive number means that Anthropic identified the theme more often among daily users. The 95\% confidence intervals refer to individual comparisons. Tables S2a and S2b report all eight outcomes and the adjustment for multiple comparisons.}
\end{exhibit}

The interviewer never asked participants to choose between the two ideas. In fact, Anthropic identified neither idea in 2,244 interviews and both in 146. Consider the remaining 1,494 interviews. Of the 100 occasional users who brought up just one idea, 75 discussed a supporting role and only 25 discussed wider use. The percentage discussing wider use rises to 46.9\% among frequent users (385 of 821) and 57.2\% among daily users (328 of 573). Thus, among participants who brought up just one idea, the share discussing wider use goes from one in four to a majority (Table S18).

\subsection{Do the same people also want to retain control?}
Do the people who discuss expanding the use of AI ever raise concerns about what it might do on its own? We can answer this question directly by examining what the same participant said at different points in the interview.

Consider first the question about reservations. Among the daily users who discussed wider use, 261 also had a classification of their reservations. In 53 of these interviews (20.3\%), Anthropic identified a concern about AI acting without human review. In other words, these participants had already expressed a reservation about letting AI act on its own when they went on to discuss expanding its use.

Consider next the question about what to preserve. Of the 283 daily users who discussed wider use and for whom we have this additional information, 59 (20.8\%) cited human control as a reason for preserving a practice. The corresponding percentage for daily users who did not discuss wider use was 21.0\% (198 of 943). Table S22 gives the counts for all three groups. The two questions cover overlapping sets of interviews, so we cannot add the 53 to the 59. Nor do we know whether a participant had the same task in mind when answering the different questions.

How do daily users compare with occasional users? Anthropic identified reservations about AI acting without review in 16.5\% of the interviews with daily users and 9.3\% of those with occasional users. The adjusted difference of six percentage points falls just short of statistical significance at the 5\% level when we account for all eight comparisons. Anthropic also supplied classifications for a smaller share of daily users' answers to this question. When we search the same answers for explicit references to review, the estimated difference is less than one point in the opposite direction (Table S19).

When asked what they wanted to preserve, 21.0\% of daily users and 22.3\% of occasional users mentioned human control, according to Anthropic. The adjusted difference is less than one percentage point. The interval in Table 2 allows for daily users to be as much as 6.7 points below or 5.3 points above occasional users. We have insufficient information to conclude that the groups value human control equally.

We can also compare the answers to the questions about change and preservation using exactly the same 3,260 interviews. After adjustment, daily users were 11.0 percentage points more likely than occasional users to discuss wider use, 15.0 points less likely to describe a supporting role and 0.6 points less likely to mention human control. Thus, the difference between groups for wider use exceeded the corresponding difference for human control by 11.7 points. For a supporting role it was 14.3 points lower. We use unrounded estimates to calculate these differences. Table S19 reports the uncertainty associated with each of these comparisons. Both distinctions are apparent in Anthropic's classifications. Neither is as clear when we search for specific expressions in participants' replies (Section F).

\subsection{What can we learn from the first reply alone?}
Suppose we read an answer to the question about change without knowing anything else about the participant. Would we still find that daily users put more emphasis on expanding the use of AI relative to keeping it in a supporting role?

For each of the two ideas, we trained a statistical model using the first replies from 78,875 other interviews. We then asked it to predict how Anthropic classified the answers in 3,883 of the 3,884 interviews in Figure 1. In one interview we could not locate the corresponding reply. The model saw only the first reply to the question about change, before Claude could ask a follow-up question.

Even with this restriction, the predicted probability that Anthropic would identify wider use was 3.6 percentage points higher for daily users than for occasional users. For a supporting role it was 6.6 points lower. Taken together, the two differences amount to 10.2 points, compared with 26.6 points for Anthropic's classifications. When we search all the replies to this question for specific expressions, we obtain a difference of 3.8 points in the same direction (Figure S1 and Tables S6 and S7b).

Which estimate should we use? The search for specific expressions identified only 36 interviews discussing wider use, including 16 daily users and no occasional users. Of the 884 interviews in which Anthropic identified wider use, only 24 contained one of these expressions. A search for specific phrases can easily miss other ways of expressing the same idea. At the same time, Claude may attribute views to participants that they did not express. A model trained to predict Claude's classifications provides no independent human check on those classifications. We have considerably more confidence in the direction of the difference in emphasis than in its size.

\subsection{How much does the selection of interviews matter?}
Participants who told us how often they used AI had more to say early in the interview (421 words, on average, compared with 304 in the full sample). We repeated the analysis giving more weight to interviews underrepresented on the characteristics we could observe. We also excluded, in turn, reports that relied on a pronoun such as \emph{it} to identify the object of use and interviews used to develop the coding rules. In each case, daily users discussed wider use more often and a supporting role less often than occasional users (Sections A--C).

Suppose, furthermore, that all 18 occasional users whose answers to the question about change went unclassified discussed wider use, while none of the 107 daily users with missing classifications did. Even then, 19.2\% of occasional users would have discussed wider use, compared with 23.7\% of daily users. The corresponding calculation for a supporting role also preserves the ordering (Section D). This exercise applies only to missing classifications among participants whose frequency of use we could determine.

\section{What happens when AI makes a mistake?}
\subsection{Giving a wrong answer and taking an unwanted action}
Consider again the difference between giving us the wrong date for an appointment and canceling the appointment without our permission. In both cases AI makes a mistake. In the second case, by the time we have a chance to intervene, the damage may already be done.

Immediately before asking about reservations, Claude asked participants how AI had made something worse for them or someone they knew. We can therefore examine whether the kind of problem people described was related to their subsequent reservations about letting AI act without review. For this comparison, we can use interviews even if participants told us nothing about how often they used AI.

We located an answer to the question about adverse experiences in 92,031 interviews. In 8,174, we identified references to factual mistakes or fabricated information. In 1,601, we identified references to AI going beyond instructions, ignoring a request or damaging someone's work. Since 177 interviews contained both kinds of descriptions, we include both in the same regression. We have no way of independently verifying the events participants described.

We have the information needed to compare the two kinds of mistakes in 68,604 interviews. According to Anthropic's classifications, participants who described an unwanted action were 6.1 percentage points more likely to express reservations about AI acting without review than those who did not describe such an action. For participants who described a factual error, the corresponding difference was only 0.6 percentage points. The difference between the two estimates is 5.5 percentage points (Table S21).

An interesting feature of this result is that we can detect it even in the participant's first reply to the next question. When we look for words referring to review in this reply, the difference between the two estimates is 2.2 percentage points. When we include follow-up replies, it is 1.8 points and the interval just includes zero. A narrower search for explicit references to checking yields a difference of 3.0 points. After excluding interviews that share lengthy phrases with other interviews, we still find a difference using Anthropic's classifications, although the difference based on review words changes sign (Table S11).

In a study in which participants used an AI agent, they sought confirmation for actions that others could see and that were hard to reverse (\refx{poch}{Pochampally et al., 2026}). In the interviews, the two questions followed one another. A participant who has just described an unwanted action has a particularly good example at hand when asked about reservations. We cannot tell how much the experience itself changed the participant's views.

\subsection{Who checks the work of AI?}
One way in which people exercise judgment when using AI is to verify the information it provides (\refx{hlee}{Lee et al., 2025}). In 1,259 interviews we found first-person references to checking in the early replies. Of these participants, 821 used more specific expressions such as \emph{double-checking} or described checking a particular answer. The other 438 qualified solely because they used the words \emph{verify} or \emph{verified}. Someone who tells us that she needs to verify an answer has given us little indication of whether she ever does.

This distinction matters. Relative to those who used neither kind of expression, participants who used only the general terms were about 21 percentage points more likely to express reservations about delegating important decisions, according to Anthropic. For participants who described checking more specifically, the difference was only half a percentage point (Table S20). Combining these groups would give a misleading impression of the relationship between checking AI's work and willingness to delegate.

Even under the more specific definition of checking, Anthropic identified human control as a reason for preserving a practice about six percentage points more often among these participants than among everyone else. The difference is smaller when we look for explicit references to control in participants' replies (Figure S2). Only 70 interviews provided information about both checking and frequency of use, including just two reports of occasional use. Consequently, these comparisons tell us little about differences in checking between daily and occasional users.

\section{Who wants to slow down AI development?}
The distinction between raising an issue and taking a position on it also matters when we consider how fast people would like AI to develop. Suppose a participant brings up artificial general intelligence (AGI) or artificial superintelligence (ASI) without any prompting. Would we expect this person to be particularly interested in accelerating the development of AI?

In 2,837 of the 2,839 English interviews in which participants mentioned AGI or ASI, the participant was the first to use either term. We focus on those who brought up AGI or ASI early in the interview and examine what they subsequently asked developers to do. Only 26 interviews provided both an early reference to AGI or ASI and a description of use frequency. We therefore examine this question separately from the comparison of daily and occasional users.

Participants who mentioned AGI or ASI early were almost twice as likely as other participants to discuss the pace of development (38.3\% compared with 19.9\%). In which direction did they want developers to move? Of the 532 participants who brought up AGI or ASI early and whose requests Anthropic classified, 149 called for slower development alone, 49 for faster development alone and six for both. Among those who specified one direction, requests to slow down outnumbered requests to speed up by three to one.

Does it follow that participants who brought up AGI or ASI early were particularly inclined to ask developers to slow down? Among those who specified one direction, 75.3\% of participants who mentioned AGI or ASI early favored slowing down. The corresponding percentage was even higher (81.9\%) among those who had not mentioned either term early (Table S12). What distinguished the former group was how often they raised the issue of speed in the first place.

The 149 participants who discussed slowing down alone constitute 28\% of all 532 participants. Furthermore, only 42 of the 204 who discussed the pace of development explicitly mentioned AGI or ASI in that answer. Many may have been discussing AI in general. Sections J and K of the supplement examine the timing of these references and the issues participants raised, including safety and catastrophic risks.

\section{Discussion}
\subsection{Whose authority would expand?}
Consider a government agency that administers public benefits. The agency receives a large number of requests to expand the use of AI. What, exactly, are people asking the agency to do?

An AI assistant could tell an applicant which documents are missing, identify a mistake in the agency's calculation of her benefits and help her appeal a denial. The agency could also use AI to review applications and issue denials before a claims officer has seen them. In the first case, expanding the use of AI could make it easier for the applicant to challenge a decision. In the second, it could make it harder for her to prevent a mistake from taking effect.

The distinction is particularly important given how daily users answered Anthropic's questions. Daily users were much more likely than occasional users to bring up wider use. Some of these same daily users had already expressed reservations about allowing AI to act without review. If an agency asks only whether people would like to expand the use of AI, it may learn very little about whose decisions they want AI to help carry out.

Other studies give us some indication of how people respond when asked about specific decisions. In Britain and Japan, respondents were more willing to accept AI assistance to legislators than to have AI make decisions in their place (\refx{pick}{Pickering et al., 2026}). In an experiment on public administration, information about the efficiency of a system could increase trust in it while reducing people's sense of control (\refx{wuttke}{Wuttke et al., 2026}).

In a November 2024 survey of 862 US respondents recruited through Prolific, \refx{companion}{Smirnov and Urbina (2026)} find that more frequent users of AI favored greater autonomy for AGI. At the same time, about 60\% of daily users opposed a hypothetical arrangement in which an AGI system eliminated crime and economic hardship while restricting personal freedom. It matters, therefore, which decisions people are being asked to delegate and on what terms. The survey and the interviews involve different participants and ask different questions. We analyze only the interviews in the present paper.

\subsection{How could we test the argument?}
One implication of the example in Section 2 is that giving people more control over an AI system could increase their willingness to use it. To examine this possibility, we could show participants the same application for benefits and give them the same information about how often AI makes a mistake. We could then vary, at random, how long it takes a claims officer to review the recommendation and how often the officer catches a mistake.

If the argument is correct, improving the quality of review should make at least some people who would otherwise oppose using AI willing to use it. We could also ask who should be able to suspend or reverse a denial if the applicant disputes one of the facts in the file. The interviews suggest why it would be useful to ask each of these questions separately.

\subsection{Limitations}
The people we study chose to use Claude, participate in an interview and authorize its release. Only a small fraction volunteered how often they used AI. Occupation, the consequences of a mistake, prior attitudes and fluency in English could all be related to what people chose to tell the interviewer. We did not use or infer participants' sex or gender and cannot establish whether the associations differ across these groups. Even with a study of this size, we cannot generalize our estimates to all AI users or to the general public.

A second limitation concerns the accuracy of automated classifications (\refx{grimmer}{Grimmer \& Stewart, 2013}, \refx{teb}{TeBlunthuis et al., 2024}). For instance, if Claude missed 30 additional references to wider use among the 243 occasional users and classified all other answers correctly, this alone would eliminate the observed difference in wider use between occasional and daily users. We do not know how plausible such a difference in accuracy is.

Several of our measures rely on the same words or learn from the same classifications and may therefore make related errors (\refx{egami}{Egami \& Shin, 2026}). A useful check would be to ask independent readers to classify answers without telling them how often the participants used AI or how Claude classified their answers. We could then examine whether Claude missed an idea or attributed it to a participant more often in one group than in another. Even perfect agreement would still leave us with a distinction between what people volunteer and what they would say if asked directly.

\clearpage
\section{Conclusion}
What would people who already use AI every day like to see it do next? In Anthropic's interviews, daily users discussed expanding the use of AI almost twice as often as occasional users did. Occasional users were much more likely to describe AI as an assistant. We can detect this difference in emphasis even from the first reply to an open-ended question about what participants would like AI to help change.

One of the advantages of an interview is that we can ask what else the same person had to say. Of the 261 daily users who discussed expanding the use of AI and whose reservations Anthropic classified, 53 had already expressed concern about AI acting without review. Claude then asked what participants wanted to preserve. Among the daily users who discussed wider use, Anthropic classified 283 answers to this question. In 59 of them, participants cited human control.

Why would someone who is enthusiastic about expanding the use of AI want to limit what it can do on its own? One possibility is that the opportunity to intervene makes using AI worthwhile in the first place. The teacher in our example saves time using AI only if she can check the assignment before giving it to her students.

Suppose the school district puts both proposals to a vote. The very same teachers could vote unanimously to give every student an AI tutor and just as unanimously to keep grading in the hands of teachers.
\clearpage
\section*{Data and code availability}
The interview data come from Anthropic's \study, version 1, released December 10, 2026, under \lic{} (\refx{data}{Anthropic, 2026c}, \refx{handa}{Handa et al., 2026}). The online supplement (Supplementary material 1) documents the analysis. The replication archive (Supplementary material 2) contains Python programs and 43 aggregate results files. It excludes transcripts, identifiers and individual records. The separate US survey contributes no observations.

\section*{Ethics}
Participants could review their interviews before authorizing public release (\refx{methods}{Anthropic, 2026a}). This secondary analysis of public data selects English interviews, pools small country groups, recodes labels and derives text indicators. It involved no contact with participants or attempts to identify them. The terms of release prohibit both.

\section*{Funding}
This research did not receive any specific grant from funding agencies in the public, commercial, or not-for-profit sectors.

\section*{Declaration of generative AI and AI-assisted technologies in the manuscript preparation process}
I conceived this study and directed every stage of the research, including its design and execution, the interpretation of the results, and the writing and presentation of the paper. I used OpenAI's ChatGPT (GPT-6.3 Astra, Max effort), including through Codex, to assist with programming, statistical analysis and figure preparation and to draft and revise most of the manuscript and supplement. The same model also suggested and ran additional analyses under my direction. I take full responsibility for this work.
\section*{Declaration of competing interest}
The author declares no relevant competing interests.
\clearpage
\begingroup
\fontsize{11.25}{14.25}\selectfont
\interlinepenalty=10000
\bibliographyblock
\setlength{\parskip}{8pt plus 1pt}
\entry{aghion}{Aghion, P., \& Tirole, J. (1997). Formal and real authority in organizations. \emph{Journal of Political Economy, 105}(1), 1--29. \url{https://doi.org/10.1086/262063}}

\entry{methods}{Anthropic. (2026a). \emph{About this study}. Your thoughts on AI. Retrieved December 14, 2026, from \url{https://institute.anthropic.com/your-thoughts-on-ai/about/}}

\entry{agents}{Anthropic. (2026b, February 18). \emph{Measuring AI agent autonomy in practice}. Retrieved December 13, 2026, from \url{https://www.anthropic.com/research/measuring-agent-autonomy}}

\entry{data}{[dataset] Anthropic. (2026c, December 10). \emph{Your thoughts on AI} (Version 1) [Data set]. Anthropic Institute. Retrieved December 14, 2026, from \url{https://institute.anthropic.com/your-thoughts-on-ai/download/}}

\entry{diet15}{Dietvorst, B. J., Simmons, J. P., \& Massey, C. (2015). Algorithm aversion: People erroneously avoid algorithms after seeing them err. \emph{Journal of Experimental Psychology: General, 144}(1), 114--126. \url{https://doi.org/10.1037/xge0000033}}

\entry{diet18}{Dietvorst, B. J., Simmons, J. P., \& Massey, C. (2018). Overcoming algorithm aversion: People will use imperfect algorithms if they can (even slightly) modify them. \emph{Management Science, 64}(3), 1155--1170. \url{https://doi.org/10.1287/mnsc.2016.2643}}

\entry{egami}{Egami, N., \& Shin, S. (2026). \emph{Debiased inference for AI-generated data without gold-standard labels: Identification via multiple imperfect measurements} [Preprint]. arXiv. \url{https://doi.org/10.48550/arXiv.2608.18294}}

\entry{grimmer}{Grimmer, J., \& Stewart, B. M. (2013). Text as data: The promise and pitfalls of automatic content analysis methods for political texts. \emph{Political Analysis, 21}(3), 267--297. \url{https://doi.org/10.1093/pan/mps028}}

\entry{handa}{Handa, K., Carter, S., Turman, K., Zhang, M., Hong, J., Larsson, C., Julapalli, M., Chen, B., Swannack, J., Kuokka, D., Wilmers, N., Zou, C., Massenkoff, M., Huang, S., McCain, M., Keenan, A., Rathi, A., Whitney, H., Farina, A., \ldots{} Stern, M. (2026, December). \emph{What half a million people want from AI}. Anthropic. Retrieved December 14, 2026, from \url{https://institute.anthropic.com/your-thoughts-on-ai/analysis/}}

\entry{hassel}{Hasselwander, M. (2026). AI agent, take over?! Task delegation to agentic AI systems in the Philippines. \emph{AI \& Society, 41}, 8641--8656. \url{https://doi.org/10.1007/s00146-026-03060-3}}

\entry{hlee}{Lee, H.-P., Sarkar, A., Tankelevitch, L., Drosos, I., Rintel, S., Banks, R., \& Wilson, N. (2025). The impact of generative AI on critical thinking: Self-reported reductions in cognitive effort and confidence effects from a survey of knowledge workers. In \emph{Proceedings of the 2025 CHI Conference on Human Factors in Computing Systems} (Article 1121, pp. 1--22). Association for Computing Machinery. \url{https://doi.org/10.1145/3706598.3713778}}

\entry{osh}{O'Shaughnessy, M. R., Schiff, D. S., Varshney, L. R., Rozell, C. J., \& Davenport, M. A. (2023). What governs attitudes toward artificial intelligence adoption and governance? \emph{Science and Public Policy, 50}(2), 161--176. \url{https://doi.org/10.1093/scipol/scac056}}

\entry{pick}{Pickering, S. D., Hansen, M. E., \& Sunahara, Y. (2026). Democracy by algorithm? Public attitudes towards AI in parliamentary decision-making in the UK and Japan. \emph{Parliamentary Affairs, 79}(4), 713--734. \url{https://doi.org/10.1093/pa/gsaf050}}

\entry{poch}{Pochampally, S., An, S., \& Chen, Y. (2026). \emph{Assistant or actor? Student trust, control, and delegation regret when using a general-purpose AI agent} [Preprint]. arXiv. \url{https://doi.org/10.48550/arXiv.2607.18257}}

\entry{shao}{Shao, Y., Zope, H., Jiang, Y., Pei, J., Nguyen, D., Brynjolfsson, E., \& Yang, D. (2025). \emph{Future of work with AI agents: Auditing automation and augmentation potential across the U.S. workforce} [Preprint]. arXiv. \url{https://doi.org/10.48550/arXiv.2506.06576}}

\entry{companion}{Smirnov, O., \& Urbina, I. (2026). \emph{AI use and the limits of delegation to artificial general intelligence}. Stony Brook University, manuscript.}

\entry{teb}{TeBlunthuis, N., Hase, V., \& Chan, C.-H. (2024). Misclassification in automated content analysis causes bias in regression. Can we fix it? Yes we can! \emph{Communication Methods and Measures, 18}(3), 278--299. \url{https://doi.org/10.1080/19312458.2023.2293713}}

\entry{wheel}{Wheeler, S., Rammouz, V., Qian, Y., Liu, Z., Wei, M., Rios, A., He, T., \& Zhou, K. (2026). \emph{What to delegate, what to preserve: Human preferences for agentic AI across everyday life and work} [Preprint]. arXiv. \url{https://doi.org/10.48550/arXiv.2611.09730}}

\entry{wuttke}{Wuttke, A., Jungherr, A., \& Rauchfleisch, A. (2026). Artificial intelligence in government: Why people feel they lose control. \emph{Journal of European Public Policy}. Advance online publication. \url{https://doi.org/10.1080/13501763.2026.2696304}}
\endgroup
\clearpage
\renewcommand{\sectionbreakhint}{\par\ifdim\pagetotal>.62\textheight\relax\newpage\fi}
\renewcommand{\runver}{Online supplement\enspace / \enspace \releaseversion}
\setcounter{page}{1}
\renewcommand{\thepage}{S\arabic{page}}
\linespread{1.08}\selectfont
\pdfbookmark[0]{Online supplement}{supplement}
\fontsize{11}{13.5}\selectfont
{\noindent\color{green}\sffamily\bfseries ONLINE SUPPLEMENT \hfill VERSION \releaseversion\quad \MakeUppercase{\releasemonth}\par}
{\LARGE\bfseries\color{ink}\noindent\titletext\par}
{\large\itshape\color{gray}\noindent\subtitletext\par}
\phantomsection\addcontentsline{toc}{section}{A.1   Selection and question coverage}
\section*{A.1\quad Selection and question coverage}
The source is Handa et al. (2026), Anthropic's \study, version 1 (December 10, 2026, \lic). Of 187,098 released interviews, 93,372 had the English language code and unique identifiers. Sorting turns by position and matching prompts only in interviewer turns left 93,083 with the Q5 transition and nonempty participant text on both sides. The 289 exclusions all lacked the two-part Q5 anchor.

\capline{Table S1a}{Participant text and provider classifications}
\begingroup\small\centering
\begin{tabular*}{\linewidth}{@{\extracolsep{\fill}}lrrrrr@{}}\toprule
Question & Text & List & Both & List only & Text only\\\midrule
Q5 Reservations & 93,083 & 69,422 & 69,422 & 0 & 23,661\\
Q6 Kind of change & 93,047 & 84,606 & 84,584 & 22 & 8,463\\
Q7 Reason to preserve & 92,627 & 71,944 & 71,785 & 159 & 20,842\\
Q8 Developer requests & 92,882 & 83,376 & 83,244 & 132 & 9,638\\\bottomrule
\end{tabular*}\par\endgroup
\nt{Text denotes a recognized participant reply. List includes an available list with an other category. Differences can reflect different segmentation or classification rules. An absent list does not imply a negative answer.}

The parser starts at the first Q5 match and advances only to higher recognized prompts. It identifies Q5--Q9 once in order in 87,618 interviews. The Q5 anchor recurs in 978, and a higher anchor precedes Q5 in ten. A missed transition can attach later words to an earlier question. Q5, Q6 and Q7 have multiple replies in 73,810, 21,009 and 13,994 interviews. Q4 uses a separate adverse-experience anchor with no substitution of a Q2 story. Anthropic allowed such substitution in some of its own harm coding.

\capline{Table S1b}{Who supplies a frequency report?}
\tbl[9.4]{lrrrr}{Indicator (\%) & Unspecified & Classified & Weighted & All}{
United States & 31.5 & 43.8 & 33.8 & 32.0 \\
At least two technical topics & 2.5 & 3.7 & 2.7 & 2.5 \\
At least two product groups & 11.4 & 17.3 & 12.4 & 11.6 \\
Personal routine & 2.0 & 3.7 & 2.3 & 2.1 \\
Checking language & 1.3 & 1.7 & 1.3 & 1.4 \\
AGI or ASI & 0.6 & 0.6 & 0.7 & 0.6 \\
Mechanism terms & 2.0 & 2.8 & 2.3 & 2.1 \\
}
\nt{Unspecified ($N=88{,}901$) excludes conflicting descriptions. Classified and weighted refer to the same 4,153 interviews. All includes 29 conflicts and totals 93,083. The United States indicator refers to the country code.}

\sectionbreakhint
\phantomsection\addcontentsline{toc}{section}{A.2   Selection into the frequency comparison}
\section*{A.2\quad Selection into the frequency comparison}
A deterministic ordering by a SHA-256 hash of a fixed prefix and the public identifier selected 10,000 development interviews. Of these, 9,972 passed the split and 414 were frequency-classifiable. The corresponding counts in the remainder are 83,111 and 3,739. The pilot and the remainder together make up the full analysis. No split constitutes independent validation.

\heading{Disclosure weights}
A logistic regression estimates $p_i$, the probability of a single frequency classification in the full split sample. Its covariates are country and initial task groups, a quadratic in log early words, early turn count, indicators for any and multiple technical topics, one and multiple product groups, mechanism terms, checking, routine, and AGI or ASI wording. Each classified observation receives weight $(4{,}153/93{,}083)/\hat p_i$, winsorized at its first and ninety-ninth percentiles (approximately 0.30 and 4.13). The effective sample size $(\sum w_i)^2/\sum w_i^2$ is 2,785. Mean early words fall from 421 to 313, compared with 304 in the full sample.

Weighting reduces several observable imbalances. It leaves open how disclosure depends on actual use or unobserved attitudes conditional on these covariates. Weighted estimates are sensitivity checks with the fitted weights treated as fixed.

Before clipping, the effective size is 2,555. After clipping, it is 2,612 for the 3,884 interviews with Q6 lists and 158 for the 243 occasional reports in that comparison. These weights target pooled balance against the broader sample. They do not balance the frequency groups against each other. General worry terms occur later in 24.9\% of classified and 15.5\% of unspecified interviews. Prior attitudes, education and reasons for disclosure could differ even after adjustment.

\heading{How strong would differential selection have to be?}
Consider hypothetical source groups whose use frequencies could be classified and whose labels could be measured in the same way. For group $g$, let $p_{1g}$ and $p_{0g}$ denote selection probabilities for positive and negative cases. Write $R_g=p_{1g}/p_{0g}$. Bayes' rule gives
\[
  \text{observed odds}_g=\text{source odds}_g\,R_g .
\]
Under equal source odds for wider use, the observed raw odds ratio would arise if $R_D/R_O=2.24$. For the supporting-role tag the reverse ratio $R_O/R_D$ is 2.06. Larger ratios could hide reversed associations. These calculations describe selection into the observed comparison, including disclosure. They are separate from varying the outcomes of reporters who lack a list (Section D).

\sectionbreakhint
\phantomsection\addcontentsline{toc}{section}{B   Frequency rules and baseline estimates}
\section*{B\quad Frequency rules and baseline estimates}
\heading{Frequency and conflicts}
Use expressions require a first-person subject, a use or interaction verb, an AI term, product, or eligible pronoun, and a frequency marker. The rules permit limited intervening phrases such as task descriptions. Illustrative constructed phrases include \emph{I sometimes use AI}, \emph{I use Claude regularly}, and \emph{I use it every weekday}. The last two may refer to equally frequent behavior. Daily takes precedence over compatible frequent cues. Low and high cues together are treated as mixed. The named variant repeats this procedure without pronouns. Someone classified as mixed by one rule can qualify under another.

The named rule still permits generic objects such as \emph{these tools}. It sends 810 original daily cases to unspecified and 13 to frequent. Ten originally mixed cases become classifiable. Negations and unclear referents can cause errors in either direction. An absent cue never defines a nonuser.

\capline{Table S2a}{Original family of eight daily versus occasional contrasts}
\tbl[9.0]{lrrrrrr}{Outcome & $N$ & Occas. & Freq. & Daily & Gap & 95\% interval}{
Wider adoption & 3,884 & 13.2 & 22.0 & 25.4 & $12.54$ & $[7.59, 17.48]$ \\
Supporting role & 3,884 & 33.7 & 24.4 & 19.8 & $-14.05$ & $[-20.42, -7.68]$ \\
Action without review & 3,281 & 9.3 & 13.6 & 16.5 & $6.04$ & $[1.54, 10.54]$ \\
Important decisions & 3,281 & 12.6 & 10.4 & 8.9 & $-3.74$ & $[-8.52, 1.04]$ \\
Acting alone (parent) & 3,281 & 23.8 & 25.7 & 26.3 & $1.29$ & $[-5.05, 7.63]$ \\
Control as a reason & 3,428 & 22.3 & 22.3 & 21.0 & $-0.71$ & $[-6.67, 5.26]$ \\
Concern language & 4,153 & 22.2 & 26.3 & 23.3 & $-0.92$ & $[-6.31, 4.47]$ \\
Slow down for safety & 3,848 & 22.0 & 20.4 & 20.1 & $-3.39$ & $[-9.19, 2.40]$ \\
}
\nt{The three middle columns show percentages. The gap is adjusted, in percentage points. All rows except concern use provider labels. Control is a reason given for preserving something. Action without review refers to a reservation.}

\capline{Table S2b}{Other comparisons and multiplicity}
\tbl[8.9]{lrrr}{Outcome & Freq. $-$ occas. & Daily $-$ freq. & Holm $p$}{
Wider adoption & $9.4$ $[4.6, 14.2]$ & $3.1$ $[0.3, 6.0]$ & $<.001$ \\
Supporting role & $-10.3$ $[-16.6, -4.0]$ & $-3.8$ $[-6.5, -1.0]$ & $<.001$ \\
Action without review & $3.3$ $[-1.0, 7.5]$ & $2.8$ $[0.1, 5.4]$ & 0.051 \\
Important decisions & $-2.2$ $[-6.9, 2.4]$ & $-1.5$ $[-3.6, 0.6]$ & 0.624 \\
Acting alone (parent) & $0.7$ $[-5.5, 6.8]$ & $0.6$ $[-2.6, 3.8]$ & 1.000 \\
Control as a reason & $-0.1$ $[-5.9, 5.8]$ & $-0.6$ $[-3.6, 2.3]$ & 1.000 \\
Concern language & $0.8$ $[-4.5, 6.1]$ & $-1.7$ $[-4.5, 1.0]$ & 1.000 \\
Slow down for safety & $-3.7$ $[-9.4, 2.0]$ & $0.3$ $[-2.4, 3.0]$ & 1.000 \\
}
\nt{The final column applies to the eight daily versus occasional estimates in S2a. The original paired family covers Q6 wider use minus support and Q5 review minus important decisions. Both have adjusted $p<.01$ within that separate family. Other matched comparisons are exploratory.}

\sectionbreakhint
\phantomsection\addcontentsline{toc}{section}{C   Alternative frequency specifications}
\section*{C\quad Alternative frequency specifications}
\capline{Table S3}{Daily versus occasional reports across specifications}
\tbl[9.1]{lrrrrrr}{Specification & Q6 $N$ & Q5 $N$ & Wider & Support & Review & Important}{
Main specification & 3,884 & 3,281 & $12.5$ & $-14.0$ & $6.0$ & $-3.7$ \\
No pronoun alone & 1,973 & 1,686 & $15.7$ & $-17.5$ & $6.4$ & $-7.5$ \\
Cue before Q4 & 3,609 & 3,024 & $10.7$ & $-14.1$ & $8.0$ & $-3.6$ \\
Restricted syntax & 3,142 & 2,612 & $8.9$ & $-15.6$ & $2.0$ & $-6.6$ \\
Excluding pilot & 3,504 & 2,946 & $13.1$ & $-13.2$ & $6.5$ & $-4.1$ \\
Same three lists & 2,688 & 2,688 & $9.9$ & $-15.4$ & $7.6$ & $-2.5$ \\
Disclosure weights & 3,884 & 3,281 & $9.4$ & $-13.6$ & $5.7$ & $-3.5$ \\
Later word count & 3,884 & 3,281 & $12.5$ & $-12.6$ & $6.5$ & $-3.0$ \\
No task indicators & 3,884 & 3,281 & $12.7$ & $-13.9$ & $6.9$ & $-3.6$ \\
No country indicators & 3,884 & 3,281 & $12.1$ & $-14.7$ & $6.0$ & $-4.2$ \\
Added early measures & 3,884 & 3,281 & $12.5$ & $-13.8$ & $6.0$ & $-4.3$ \\
Extended controls & 3,873 & 3,270 & $11.8$ & $-13.3$ & $5.4$ & $-4.3$ \\
U.S. only & 1,705 & 1,437 & $10.4$ & $-11.1$ & $8.1$ & $-3.2$ \\
Outside U.S. & 2,179 & 1,844 & $13.9$ & $-15.8$ & $4.9$ & $-4.3$ \\
Logit standardization & 3,884 & 3,281 & $12.6$ & $-14.3$ & $5.9$ & $-3.9$ \\
Missing list as zero & 4,153 & 4,153 & $11.6$ & $-13.0$ & $3.8$ & $-3.4$ \\
}
\nt{Each contrast is in percentage points. The two Q6 columns capture adoption and a supporting role. The Q5 outcomes concern acting without review and making important decisions. Intervals for each cell are available in the replication files.}

The named variant identifies 127 occasional, 1,215 frequent and 776 daily reports. Its review estimate is 6.42 points ($-0.36$ to 13.21). The restricted-syntax row requires a match beginning with selected first-person forms of using, working with, or relying on a tool. It retains 1,570 daily reports and only 44 occasional reports. Its wider-adoption estimate is 8.86 points ($-3.18$ to 20.90). Precision is sensitive to how an occasional report qualifies.

The common sample requires Q5, Q6 and Q7 lists. Later word count adds a quadratic in the log length of all later answers, which may itself depend on attitudes. Added early measures include all eight indicators in Table S5. Extended controls also incorporate source tags for software and automation and Q4 error and action accounts, with a separate flag for unavailable Q4. The last-task tags share the original classifier's access to the full interview.

Logit standardization averages fitted probabilities at each frequency over the same observed covariates and takes their difference. The logit pools country groups below 100 to limit sparse cells. The delta method uses a sandwich covariance. For adoption, supporting role, and review the logit intervals are [7.87, 17.26], [$-20.68$, $-8.01$], and [1.23, 10.67] points.

The cue-before-Q4 restriction retains the original frequency classification if any qualifying cue occurs before Q4. It does not recalculate the category using the shorter window. 

\sectionbreakhint
\phantomsection\addcontentsline{toc}{section}{D   Missing outcomes and classification error}
\section*{D\quad Missing outcomes and classification error}
The absence of a provider tag list can reflect a skipped question, a refusal, an off-topic answer, or the absence of something the participant considers worth mentioning. The main specifications condition on the relevant list being available. The last row in Table S3 instead counts the presence of a tag among all frequency reporters, which is a different outcome.

\heading{Worst-case assignment}
Let $n_g$ be all classified observations in frequency group $g$, $a_g$ the positive labels, and $m_g$ the number lacking a list. If every missing outcome could be coded either way, the minimum possible group rate is $L_g=a_g/n_g$ and the maximum is $U_g=(a_g+m_g)/n_g$. The raw daily minus occasional contrast lies between $L_D-U_O$ and $U_D-L_O$.

\capline{Table S4}{Bounds under arbitrary assignment of missing lists}
\tbl[9.4]{lrrrrrr}{Outcome & Occ. low & Occ. high & Daily low & Daily high & Min. & Max.}{
Wider adoption & 12.3 & 19.2 & 23.7 & 30.4 & $4.5$ & $18.1$ \\
Supporting role & 31.4 & 38.3 & 18.5 & 25.2 & $-19.9$ & $-6.3$ \\
Action without review & 7.7 & 25.7 & 12.3 & 38.0 & $-13.4$ & $30.4$ \\
Important decisions & 10.3 & 28.4 & 6.6 & 32.4 & $-21.8$ & $22.0$ \\
Control as a reason & 19.2 & 33.3 & 16.9 & 36.4 & $-16.4$ & $17.3$ \\
Acting alone (parent) & 19.5 & 37.5 & 19.5 & 45.3 & $-18.0$ & $25.8$ \\
Slow down for safety & 19.5 & 30.7 & 18.7 & 25.5 & $-11.9$ & $6.0$ \\
}
\nt{Rates are percentages. Min. and max. are percentage points. These are logical bounds in the observed sample, without sampling intervals or covariate adjustment. They take the labels on available lists as given and do not address selective disclosure of frequency.}

\heading{Omission on an available list}
Suppose the higher raw rate $H$ is correct and the lower rate $L$ has only false negatives. Equality requires that the lower group miss a fraction $1-L/H$ of its true positives. For wider use, $H=378/1{,}491$ and $L=32/243$. Equality requires 48.1\% missed, or 30 additional positives to reach or cross it. For a supporting role, $H=82/243$ and $L=295/1{,}491$, giving 41.4\% and 209 additional positives. Smaller errors in opposite directions across groups could also erase the differences.

\heading{The review denominator}
A short negative first Q5 reply without a list occurs in 112 of 1,598 daily and 10 of 261 occasional accounts. This helps explain why Q5 availability might differ. A short reply cannot classify every absent list. Across all 4,153 reporters the adjusted first-reply and all-reply review-word differences are $-0.79$ and $+0.04$ points. On the 3,281 with lists the corresponding figures are $-1.63$ and $-0.80$.

\sectionbreakhint
\phantomsection\addcontentsline{toc}{section}{E   Early language and later themes}
\section*{E\quad Early language and later themes}
The model includes one and at least two product groups (32,849 and 10,832 matches), one and at least two technical topics (15,433 and 2,370), mechanism terms (1,916), personal or shared routine wording (1,926), checking (1,259) and early AGI or ASI (560). The comparison is with no match in each domain. Mechanism terms include training data and next-token prediction. A correct explanation is never required.

\capline{Table S5a}{Desired changes and reservations}
\tbl[8.1]{lrrrr}{Early indicator & Wider & Support & Review & Important}{
One product group & $1.6$ $[0.9, 2.2]$ & $-1.5$ $[-2.1, -0.9]$ & $0.4$ $[-0.1, 1.0]$ & $-2.2$ $[-2.7, -1.8]$ \\
2+ product groups & $2.1$ $[1.2, 3.0]$ & $-2.1$ $[-3.1, -1.2]$ & $0.2$ $[-0.6, 1.0]$ & $-4.1$ $[-4.8, -3.4]$ \\
One technical topic & $1.9$ $[1.1, 2.7]$ & $-1.9$ $[-2.7, -1.1]$ & $3.3$ $[2.6, 4.1]$ & $0.5$ $[-0.1, 1.1]$ \\
2+ technical topics & $0.3$ $[-1.5, 2.2]$ & $-2.2$ $[-4.1, -0.3]$ & $4.5$ $[2.7, 6.3]$ & $0.9$ $[-0.6, 2.3]$ \\
Mechanism terms & $-0.7$ $[-2.7, 1.3]$ & $1.8$ $[-0.4, 3.9]$ & $-1.4$ $[-3.3, 0.4]$ & $-0.5$ $[-2.1, 1.1]$ \\
Routine language & $1.0$ $[-1.0, 2.9]$ & $0.5$ $[-1.5, 2.5]$ & $1.8$ $[0.0, 3.7]$ & $4.2$ $[2.5, 6.0]$ \\
Checking language & $-3.0$ $[-5.3, -0.8]$ & $7.0$ $[4.4, 9.7]$ & $2.0$ $[-0.2, 4.1]$ & $7.5$ $[5.3, 9.8]$ \\
AGI or ASI & $-0.5$ $[-4.0, 3.1]$ & $-5.5$ $[-8.9, -2.1]$ & $1.3$ $[-2.2, 4.8]$ & $-1.0$ $[-3.8, 1.7]$ \\
}
\nt{The first two columns use 84,606 interviews. The last two use 69,422. Entries are adjusted percentage-point differences and nominal 95\% intervals.}

\capline{Table S5b}{Other reservations, human control, concern and pace}
\tbl[8.1]{lrrrr}{Early indicator & Acting alone & Control & Worry & Slower}{
One product group & $-1.4$ $[-2.1, -0.7]$ & $-2.2$ $[-2.8, -1.5]$ & $-0.1$ $[-0.6, 0.4]$ & $-0.3$ $[-0.9, 0.2]$ \\
2+ product groups & $-3.2$ $[-4.3, -2.2]$ & $-3.3$ $[-4.2, -2.3]$ & $-1.1$ $[-1.9, -0.2]$ & $-1.3$ $[-2.2, -0.5]$ \\
One technical topic & $4.4$ $[3.4, 5.3]$ & $-0.5$ $[-1.4, 0.3]$ & $0.2$ $[-0.5, 0.9]$ & $1.0$ $[0.2, 1.7]$ \\
2+ technical topics & $5.7$ $[3.6, 7.9]$ & $0.4$ $[-1.6, 2.3]$ & $0.8$ $[-1.0, 2.6]$ & $0.9$ $[-0.9, 2.7]$ \\
Mechanism terms & $-2.5$ $[-4.8, -0.2]$ & $-1.2$ $[-3.4, 1.0]$ & $-1.4$ $[-3.3, 0.6]$ & $-2.0$ $[-3.8, -0.1]$ \\
Routine language & $4.3$ $[2.0, 6.6]$ & $3.6$ $[1.4, 5.8]$ & $-0.6$ $[-2.3, 1.1]$ & $-0.3$ $[-2.0, 1.5]$ \\
Checking language & $7.1$ $[4.3, 9.9]$ & $9.9$ $[7.1, 12.8]$ & $4.4$ $[2.1, 6.7]$ & $-1.1$ $[-3.2, 1.0]$ \\
AGI or ASI & $1.7$ $[-2.5, 6.0]$ & $-2.7$ $[-6.4, 0.9]$ & $-1.6$ $[-4.9, 1.8]$ & $10.9$ $[7.0, 14.7]$ \\
}
\nt{Sample sizes are 69,422, 71,944, 93,083 and 83,376. Worry is lexical. The other columns are provider labels. The original family of 64 coefficients across S5a--b has 24 Holm-adjusted $p$ values below .05.}

Product rules combine related services into twelve groups. Technical topics cover models, prompting and context, agents and tools, software integration, and training or retrieval. Claude Code enters both a product group and the agent family. Routine wording allows \emph{my} or \emph{our}. A reference to a team workflow can qualify. None measures knowledge or verified use of a tool.

\sectionbreakhint
\phantomsection\addcontentsline{toc}{section}{F   Matched labels and phrases}
\section*{F\quad Matched labels and phrases}
The paired analyses hold the sample, controls and comparison group fixed. The estimates below are daily minus occasional differences in percentage points. The initial reply precedes any Q6 follow-up. All replies include the initial reply. A positive value in the final column places relatively more weight on the wider-use theme in daily accounts.

\capline{Table S6}{The components of the Q6 contrast in Figure S1}
\tbl[8.65]{lrrr}{Method & Wider use & Supporting role & Wider minus support}{
Any tag & $12.54$ $[7.60, 17.48]$ & $-14.05$ $[-20.42, -7.67]$ & $26.59$ $[18.13, 35.05]$ \\
Main tag & $9.21$ $[5.85, 12.57]$ & $-8.21$ $[-13.27, -3.15]$ & $17.42$ $[11.01, 23.83]$ \\
First reply & $0.93$ $[0.42, 1.44]$ & $-3.09$ $[-6.31, 0.12]$ & $4.02$ $[0.76, 7.29]$ \\
All replies & $1.04$ $[0.48, 1.59]$ & $-2.77$ $[-6.00, 0.45]$ & $3.81$ $[0.52, 7.10]$ \\
Tag minus words & $11.50$ $[6.55, 16.46]$ & $-11.27$ $[-17.89, -4.65]$ & $22.77$ $[14.21, 31.33]$ \\
}
\nt{Each row uses 3,883 interviews, with 243 occasional, 2,149 frequent and 1,491 daily reports. The final row subtracts all-reply wording from any-rank labels, using unrounded values. Brackets give nominal 95\% HC3 intervals.}

\heading{Scant direct matches}
The counts in frequency order are 0, 20 and 16 for wider use and 15, 133 and 55 for assistance. Raw daily minus occasional differences are $+1.07$ points for wider use and $-2.48$ for assistance. Newcombe intervals based on separate score limits are $[-0.54,1.74]$ and $[-6.34,0.15]$. Two-sided Fisher tests give $p=.149$ and $.078$. These raw comparisons supplement the adjusted regressions. With no occasional hits for wider use, the usual regression variance warrants particular caution.

Using all 4,152 classified Q6 texts yields $+1.01$ for wider use and $-2.57$ for assistance. With a quadratic in log Q6 length on the matched sample the difference of the two wording estimates is $+3.72$ points. Answer length may itself reflect the emphasis of an answer.

\heading{Across Q6 and Q7}
Among 3,260 with both lists, 212 report occasional, 1,822 frequent and 1,226 daily use. On the 3,257 also having text for both, the wider-use minus control contrast is $+11.86$ $[3.61,20.11]$ by tag. Wider-use phrases minus agency phrases give $-0.54$ $[-2.64,1.56]$. Supporting role minus control gives $-14.28$ $[-23.58,-4.97]$ by tag and $-2.88$ $[-6.72,0.95]$ by wording. Differences between prompts are most evident in the tags.

\sectionbreakhint
\phantomsection\addcontentsline{toc}{section}{G   Models that see only the answer}
\section*{G\quad Models that see only the answer}
For each question, training requires both a list and recognized text in an interview without a classifiable frequency. Evaluation uses only classified interviews with both. We remove training answers identical after normalization to any evaluation answer in that window. Vocabulary, weights and model fitting use the remaining training answers. Similar passages can still cross the split. The design is exploratory. The analyst had seen earlier results before devising the prediction check.

Tokens of at least two word characters and adjacent pairs enter if they appear in ten or more training answers. All-reply models concatenate the participant replies in order. Each nonzero count $t$ is transformed to $1+\log t$, multiplied by $1+\log[(1+n)/(1+d)]$ for $d$ training documents containing that feature among $n$, then scaled to give each nonzero document vector unit Euclidean length. A separate logistic regression with an intercept and an $L_2$ penalty predicts each binary label. We use inverse penalty strength $C=1$ and show $C=10$ as a weaker penalty. No threshold converts predicted probabilities to labels.

\capline{Table S7a}{Prediction in interviews excluded from training}
\tbl[8.9]{llrrrrrr}{Target & Text & Train & Removed & Test & AUC & Brier & Constant}{
Q6 wider use & first & 78,875 & 1,826 & 3,883 & 0.836 & 0.128 & 0.176 \\
Q6 support & first & 78,875 & 1,826 & 3,883 & 0.896 & 0.100 & 0.179 \\
Q6 wider use & all & 80,690 & 11 & 3,883 & 0.850 & 0.122 & 0.176 \\
Q6 support & all & 80,690 & 11 & 3,883 & 0.916 & 0.094 & 0.179 \\
Q5 review & first & 65,756 & 385 & 3,281 & 0.933 & 0.061 & 0.124 \\
Q5 review & all & 66,141 & 0 & 3,281 & 0.957 & 0.054 & 0.124 \\
Q7 control & first & 66,910 & 1,452 & 3,423 & 0.912 & 0.089 & 0.170 \\
Q7 control & all & 68,003 & 359 & 3,423 & 0.933 & 0.082 & 0.170 \\
}
\nt{For $C=1$, AUC measures discrimination between cases with and without a provider label. The Brier score averages squared prediction errors, with smaller values better. Constant uses the training prevalence. Removed counts records excluded from training for matching an evaluation text. Performance against a provider label does not measure validity against human judgment.}

\capline{Table S7b}{Daily minus occasional differences in predicted label scores}
\tbl[8.7]{lrrrr}{Outcome & First, $C=1$ & All, $C=1$ & First, $10$ & All, $10$}{
Q6 wider use & $3.60$ $[1.14, 6.05]$ & $3.50$ $[0.82, 6.18]$ & $5.15$ & $4.55$ \\
Q6 supporting role & $-6.63$ $[-10.28, -2.98]$ & $-6.49$ $[-10.24, -2.74]$ & $-8.50$ & $-8.12$ \\
Q6 difference & $10.23$ $[5.84, 14.61]$ & $9.99$ $[5.39, 14.59]$ & $13.65$ & $12.67$ \\
Q5 review & $1.98$ $[-0.99, 4.95]$ & $3.03$ $[0.20, 5.87]$ & $1.70$ & $3.16$ \\
Q7 control & $0.83$ $[-2.46, 4.12]$ & $0.88$ $[-2.61, 4.38]$ & $1.19$ & $1.70$ \\
}
\nt{Equation (3) in Section M uses 100 times the predicted probability or difference of probabilities. Intervals condition on fitted models, excluding training uncertainty. For Q6 the observed tag contrast minus the first-reply prediction contrast at $C=1$ is $16.36$ points $[9.76,22.96]$. The residual can include model error, regularization, omitted context and differences in wording across groups.}

\sectionbreakhint
\phantomsection\addcontentsline{toc}{section}{H   Review and checking language}
\section*{H\quad Review and checking language}
\capline{Table S8}{Outcomes measured only from participant wording}
\tbl[8.8]{lrrrr}{Later words & Freq. $N$ & Daily $-$ occas. & Checking & 2+ topics}{
Review, first reply & 4,153 & $-0.8$ $[-3.8, 2.2]$ & $4.3$ $[2.8, 5.8]$ & $1.2$ $[0.2, 2.3]$ \\
Review, all Q5 & 4,153 & $0.0$ $[-3.4, 3.5]$ & $5.6$ $[3.8, 7.4]$ & $1.4$ $[0.2, 2.7]$ \\
Explicit checks, Q5 & 4,153 & $-0.6$ $[-3.1, 1.8]$ & $4.6$ $[3.3, 6.0]$ & $0.1$ $[-0.6, 0.8]$ \\
High stakes, Q5 & 4,153 & $-1.1$ $[-3.4, 1.2]$ & $5.8$ $[4.3, 7.2]$ & $-0.2$ $[-0.9, 0.4]$ \\
Assistance, Q6 & 4,152 & $-2.6$ $[-5.6, 0.4]$ & $2.2$ $[0.8, 3.6]$ & $0.2$ $[-0.8, 1.1]$ \\
Automation, Q6 & 4,152 & $-1.2$ $[-4.4, 2.1]$ & $1.6$ $[0.2, 3.1]$ & $0.9$ $[-0.2, 2.1]$ \\
Agency, Q7 & 4,141 & $1.1$ $[-0.7, 2.8]$ & $4.9$ $[3.5, 6.3]$ & $-0.8$ $[-1.5, -0.2]$ \\
Approval, Q7 & 4,141 & $1.2$ $[0.0, 2.5]$ & $4.0$ $[2.7, 5.3]$ & $-0.7$ $[-1.3, -0.2]$ \\
Retain or refuse & 4,153 & $-0.9$ $[-2.8, 1.0]$ & $2.3$ $[1.3, 3.4]$ & $0.0$ $[-0.6, 0.5]$ \\
}
\nt{The first contrast uses all classified accounts with eligible text. The remaining two columns use the joint model with 93,083 for Q5 and the later window, 93,047 for Q6, and 92,627 for Q7. Each estimate is in points with a nominal 95\% interval. Table S6 reports the Q6 wider-use rule on matched cases.}

Review includes checking, verification, supervision, approval and sign-off. Explicit checks include a human review, a final say or absence of permission. Stakes cover major or consequential decisions. Assistance includes augmentation and human involvement. Automation includes handing off work. Agency includes freedom of choice and human judgment. Q7 approval uses the explicit-check rule. The last row searches later replies for language retaining human control or rejecting AI decisions.

\capline{Table S9}{Alternative checking and technical measures}
\tbl[9.0]{lrrrrr}{Predictor and rule & Support & Important & Control & Review & Worry}{
Broad rule & $7.0$ & $7.5$ & $9.9$ & $2.0$ & $4.4$ \\
Narrow rule & $4.8$ & $0.4$ & $5.6$ & $1.7$ & $2.2$ \\
Cue before Q4 & $8.3$ & $3.9$ & $6.8$ & $1.2$ & $5.1$ \\
General verb only & $11.0$ & $20.6$ & $17.3$ & $2.5$ & $8.5$ \\
Narrow match & $4.9$ & $0.5$ & $5.7$ & $1.7$ & $2.3$ \\
Same lists & $7.6$ & $8.8$ & $9.8$ & $2.0$ & $5.2$ \\
Add later word count & $6.5$ & $7.4$ & $9.7$ & $1.8$ & $3.9$ \\
Exclude frequency cases & $6.6$ & $6.9$ & $9.9$ & $2.3$ & $4.2$ \\
Additional controls & $6.5$ & $7.3$ & $9.7$ & $2.3$ & $4.3$ \\
Agent topic & $-2.6$ & $0.9$ & $-0.1$ & $4.9$ & $0.7$ \\
Other topics, any & $-0.4$ & $-0.1$ & $-0.8$ & $0.5$ & $0.2$ \\
2+ technical topics & $-2.2$ & $0.9$ & $0.4$ & $4.5$ & $0.8$ \\
Two or more, extended & $-2.0$ & $0.7$ & $0.4$ & $3.5$ & $0.9$ \\
}
\nt{Adjusted differences in points. Rows 4 and 5 enter together, with neither as reference. The agent row separates the agent family from the count of remaining topics. The next row omits the agent family. The common sample requires Q5, Q6 and Q7 lists. The extended models add frequency categories, software and automation tags, Q4 failure terms and Q4 length.}

\sectionbreakhint
\phantomsection\addcontentsline{toc}{section}{I.1   Checking, failure and recurring language}
\section*{I.1\quad Checking, failure and recurring language}
\capline{Table S10}{Matched control and agency measures in Q7}
\begingroup\small\centering
\begin{tabular*}{\linewidth}{@{\extracolsep{\fill}}lrrr@{}}\toprule
Early rule & Control tag & Agency, first reply & Agency, all replies\\\midrule
Broad & $9.98\ [7.14,12.81]$ & $5.60\ [3.89,7.30]$ & $5.85\ [4.11,7.60]$\\
Narrow & $5.65\ [2.23,9.07]$ & $1.44\ [-0.14,3.03]$ & $1.36\ [-0.25,2.97]$\\\bottomrule
\end{tabular*}\par\endgroup
\nt{All entries use the same 71,785 interviews. Each rule is compared with absence of that match in a separate model. Intervals are nominal 95\% intervals.}

The first-person rule includes obligations and intentions. Narrow matches include checking a specified answer, source or output as well as double-, cross- or fact-checking. An alternative object rule adds 261 cases outside the broad definition and drops 259 inside it. Its control-tag coefficient is $+7.18$ points $[4.41,9.94]$. The pre-Q4 rule has 330 matches and gives $+6.77$ $[1.40,12.13]$. On 69,422 Q5 lists, broad checking predicts $+6.54$ for review words and $+1.97$ for the provider tag. Shared vocabulary can also favor a direct word measure.

\heading{Two kinds of Q5 reservation}
On the same 3,281 Q5 lists the daily coefficient for the Q5 review tag minus important decisions is $+9.78$ $[3.31,16.25]$. For review words minus stakes wording it is $+0.71$ $[-3.84,5.26]$. The paired difference between methods is $+9.07$ $[1.43,16.71]$.

The first label can indicate unease with a procedure and the second unease about the scope of the task. Of 3,088 interviews with Q5 and Q6 lists, 106 received both wider-use and review labels. Only 2 of 200 occasional accounts had both. Those cells offer little evidence about complementarity for the same task.

\heading{Technology and comparisons across prompts}
There are 11,914 early references to agents or tools. In the model separating this family from other topics, its review association is $+4.88$ and its control association $-0.11$. The paired difference on 57,214 common lists is $+5.05$ $[3.72,6.39]$. Using any non-agent topic with the agent category omitted gives $+0.54$ on review. Just 22 interviews combine broad checking with two or more technical topics. Additive comparisons do not describe the practices of an individual who does both.

\heading{Comparing failures in Q4}
For coefficient vector $\hat b$ with covariance $\hat V$, the standard error of $a'\hat b$ is $\sqrt{a'\hat V a}$. Table S21 assigns $+1$ to action and $-1$ to fact. The action--fact contrast for the review tag exceeds the one for important decisions by $3.60$ $[0.57,6.64]$, whereas review words minus stakes words give $-0.69$ $[-2.63,1.26]$. Requiring a first-reply first-person marker retains 959 action and 5,358 factual accounts.

\sectionbreakhint
\phantomsection\addcontentsline{toc}{section}{I.2   Sensitivity to recurring phrases}
\section*{I.2\quad Sensitivity to recurring phrases}
Seven usable interviews share an exact lowercased and trimmed participant turn of at least 160 characters. A shorter passage can recur inside otherwise different replies. For each early participant turn, the screen lowercases and normalizes punctuation, extracts runs of English letters or digits and forms every sequence of eight consecutive tokens. It never joins turns. Multiple copies in one interview count once. In-memory 128-bit digests identify matches across interviews, with negligible collision risk under a uniform-hash assumption.

The first screen considers replies containing broad checking language, within the 1,259 interviews with that marker. It excludes 56 of the 438 general-only cases and 22 of the 821 narrower matches. After inspecting this result, a second screen considers all early replies in all usable interviews. It retains 57,927, including 132 occasional, 888 frequent and 642 daily accounts. Neither procedure distinguishes quotation, ordinary shared vocabulary and copying. The broader restriction selects for length and phrasing, changing the sample in ways unrelated to coding accuracy.

\capline{Table S11}{Reestimating the comparisons after each exclusion}
\tbl[8.6]{lrrrr}{Contrast & $N$ & Checking replies only & $N$ & All early replies}{
Q6 tag difference & 3,874 & $26.54$ $[18.07, 35.00]$ & 1,536 & $26.44$ $[14.25, 38.62]$ \\
Q6 word difference & 3,873 & $3.80$ $[0.51, 7.09]$ & 1,535 & $3.74$ $[-0.83, 8.31]$ \\
Control tag, broad & 71,873 & $7.32$ $[4.45, 10.19]$ & 43,131 & $6.04$ $[2.16, 9.91]$ \\
Control tag, narrow & 71,873 & $5.62$ $[2.16, 9.07]$ & 43,131 & $7.12$ $[2.42, 11.83]$ \\
Agency words, broad & 92,549 & $2.71$ $[1.44, 3.99]$ & 57,613 & $0.34$ $[-0.76, 1.44]$ \\
Important decisions, broad & 69,347 & $3.40$ $[1.29, 5.52]$ & 41,228 & $-1.43$ $[-3.71, 0.84]$ \\
Checks vs. topics & 57,145 & $-8.71$ $[-13.38, -4.04]$ & 33,063 & $-1.18$ $[-7.65, 5.29]$ \\
Q4 failures, review tag & 68,529 & $5.64$ $[3.32, 7.95]$ & 40,701 & $6.52$ $[3.40, 9.64]$ \\
Q4 failures, review words & 68,529 & $1.49$ $[-0.34, 3.32]$ & 40,701 & $-0.86$ $[-3.01, 1.30]$ \\
Early AGI/ASI, pace tag & 83,300 & $16.05$ $[11.90, 20.19]$ & 51,130 & $11.99$ $[6.49, 17.50]$ \\
}
\nt{Estimates in percentage points with nominal 95\% intervals. Both columns remove flagged interviews. Q6 rows compare daily with occasional accounts on wider use minus support. Broad and narrow refer to the checking rules. Important refers to the Q5 decision tag. Checks vs. topics contrasts broad checking and two or more technical topics on review minus control. Q4 rows compare action and factual accounts. The last row uses any Q8 pace label.}

The corresponding full-sample contrast of checking versus technical topics is $-11.56$ $[-16.15,-6.97]$. The narrower rule gives $-6.36$ $[-11.59,-1.14]$ on the same 57,214 interviews. After the wider screen the broad estimate is close to zero. There is little basis here for ranking users by a single underlying preference for oversight.

\sectionbreakhint
\phantomsection\addcontentsline{toc}{section}{J   Early terminology and development speed}
\section*{J\quad Early terminology and development speed}
The advanced-AI rule accepts AGI in either case and its expanded name, excluding cases with selected tax expressions in the same turn. ASI requires the capitalized abbreviation or the expanded name. Ambiguity can remain. Among all 93,372 interviews, 2,504 match AGI and 626 ASI, with 291 overlapping. Of the 560 early matches in usable interviews, 471 refer only to AGI, 61 only to ASI and 28 to both. A total of 158 interviews have an early and a later term.

\capline{Table S12}{Early AGI or ASI wording and Q8 pace labels}
\tbl[9.1]{lrrrr}{Outcome & No early term & Early term & Gap & 95\% interval}{
Any pace request & 16,467 (19.9) & 204 (38.3) & $16.31$ & $[12.17, 20.46]$ \\
Slower only & 13,213 (15.9) & 149 (28.0) & $10.17$ & $[6.36, 13.98]$ \\
Faster only & 2,925 (3.5) & 49 (9.2) & $5.46$ & $[2.99, 7.93]$ \\
Faster, given one direction & 2,925 (18.1) & 49 (24.7) & $6.95$ & $[0.86, 13.05]$ \\
}
\nt{Counts and percentages. The first three rows use all Q8 lists (82,844 and 532). The fourth conditions on a single direction (16,138 and 198). A total of 329 and six, respectively, received both labels. The adjusted difference for receiving both labels is $+0.69$ $[-0.22,1.59]$. Gaps compare early mention with no early mention in the joint model.}

\capline{Table S13}{Restrictions and alternative pace definitions}
\tbl[9.1]{lrrr}{Model & Either direction & Slow down & Speed up}{
Core model & $16.3$ $[12.2, 20.5]$ & $10.9$ $[7.0, 14.7]$ & $6.1$ $[3.5, 8.7]$ \\
No early pace cues & $12.1$ $[7.3, 16.9]$ & $8.2$ $[3.8, 12.7]$ & $4.5$ $[1.7, 7.4]$ \\
No later AGI or ASI & $13.8$ $[8.9, 18.6]$ & $9.1$ $[4.6, 13.6]$ & $5.6$ $[2.6, 8.6]$ \\
Outside pilot & $15.0$ $[10.6, 19.3]$ & $9.9$ $[5.9, 14.0]$ & $5.7$ $[3.0, 8.4]$ \\
Adjust for Q8 length & $16.2$ $[12.1, 20.4]$ & $10.8$ $[6.9, 14.7]$ & $6.1$ $[3.5, 8.7]$ \\
Exclude interviewer first & $16.3$ $[12.2, 20.5]$ & $10.9$ $[7.0, 14.7]$ & $6.1$ $[3.5, 8.7]$ \\
}
\nt{Here each directional indicator allows the other direction as well. Estimates use the public Q8 labels. The original provider study used a separate full-interview procedure to assess speed. Early pace cues can concern unrelated subjects. The length adjustment adds a quadratic in log Q8 words.}

On all 92,882 Q8 texts, slowing terms occur in 41 of 560 early cases and 2,308 of 92,322 others. Acceleration terms occur in nine and 581. Product speed can qualify, and negations are possible. Among the 83,244 common cases, first-reply pace words give $+4.59$ points $[2.19,6.99]$ and all replies $+4.54$ $[2.09,6.99]$. Slowing terms give $+4.06$ $[1.78,6.35]$. Of the 204 early cases with a pace label, 71 repeat an advanced term anywhere later and 42 in Q8 itself. Even a same-answer mention need not be the subject of the request.

\sectionbreakhint
\phantomsection\addcontentsline{toc}{section}{K.1   When advanced AI enters the discussion}
\section*{K.1\quad When advanced AI enters the discussion}
\capline{Table S14}{First participant references from Q5 onward}
\tbl[9.15]{lrrr}{Earlier indicator & First mention & With safeguards & Conditional}{
One product group & $0.2$ $[0.0, 0.4]$ & $0.0$ $[-0.1, 0.1]$ & $-1.2$ $[-4.9, 2.5]$ \\
2+ product groups & $1.2$ $[0.8, 1.6]$ & $0.2$ $[0.1, 0.4]$ & $-0.7$ $[-5.5, 4.2]$ \\
One technical topic & $1.3$ $[1.0, 1.7]$ & $0.4$ $[0.2, 0.5]$ & $3.4$ $[-0.6, 7.5]$ \\
2+ technical topics & $2.3$ $[1.3, 3.3]$ & $0.5$ $[0.0, 1.0]$ & $1.9$ $[-6.3, 10.1]$ \\
Mechanism terms & $0.5$ $[-0.6, 1.5]$ & $0.2$ $[-0.3, 0.8]$ & $0.8$ $[-8.9, 10.5]$ \\
Routine language & $-0.2$ $[-1.0, 0.6]$ & $-0.1$ $[-0.5, 0.2]$ & $-3.4$ $[-14.0, 7.2]$ \\
Checking language & $-0.9$ $[-1.7, -0.2]$ & $-0.3$ $[-0.6, 0.0]$ & $-4.4$ $[-20.3, 11.5]$ \\
}
\nt{The first two columns use 92,523 interviews with no early participant term. The second requires an advanced term and a safeguard term in the same reply. The third conditions on any later mention ($N=2,263$). Adjusted differences in points with nominal 95\% intervals. Four of these 21 contrasts have Holm-adjusted $p<.05$.}

Of the 2,263 new references, 420 interviews include a same-reply safeguard match. Technical language distinguishes who brings up the subject more clearly than the use of safeguards vocabulary conditional on a mention. That conditional comparison selects speakers who raise the topic. Safeguard wording can refer to oversight, regulation, autonomy, alignment or rights.

\capline{Table S15}{Comparisons within interviews that contain a later term}
\tbl[9.15]{lrrrr}{Theme & Other & AGI/ASI & Q adj. & Q and length}{
Safety or alignment & 5.7 & 17.3 & $7.85$ & $5.70$ $[4.30, 7.11]$ \\
Control or decisions & 7.4 & 12.2 & $5.31$ & $2.40$ $[1.08, 3.73]$ \\
Existential or catastrophic risk & 1.3 & 5.6 & $3.64$ & $3.02$ $[2.11, 3.93]$ \\
Governance or rights & 10.4 & 15.0 & $2.66$ & $-1.08$ $[-2.53, 0.37]$ \\
Benefit terms & 7.5 & 15.9 & $6.29$ & $3.41$ $[1.99, 4.83]$ \\
Concern language & 4.1 & 4.9 & $2.19$ & $0.82$ $[-0.09, 1.74]$ \\
}
\nt{The first two columns are raw percentages for 13,576 other and 2,813 term-bearing replies. The remaining columns give percentage-point differences with interview and question effects, then with quadratic log length. Intervals cluster by interview.}

The estimating equation for theme $k$ in reply $r$ of interview $i$ is
\[
 Z_{irk}=\alpha_{ik}+\lambda_{q(r)k}+\theta_k A_{ir}+g_k(\log(1+w_{ir}))+e_{irk}.
\]
$A$ indicates a term and $w$ counts words. The full model has a quadratic $g_k$. The question model omits it. Standard errors cluster within interviews and multiply the covariance by $G/(G-1)$ for $G$ interviews. With additive interview and question indicators, the comparison can use different questions within a conversation. Q8 and Q9 supply 1,063 and 797 of the term-bearing replies. Median lengths are 62 words with a term and 36 without.

\sectionbreakhint
\phantomsection\addcontentsline{toc}{section}{K.2   How much does the choice of reply matter?}
\section*{K.2\quad How much does the choice of reply matter?}
\capline{Table S16}{Equal weighting and comparison within a single question}
\tbl[9.2]{lrr}{Theme & Balanced replies & Same interview and question}{
Safety or alignment & $5.24$ $[3.83, 6.64]$ & $0.06$ $[-3.31, 3.43]$ \\
Control or decisions & $2.41$ $[1.04, 3.77]$ & $1.15$ $[-1.90, 4.20]$ \\
Existential or catastrophic risk & $3.05$ $[2.09, 4.01]$ & $4.36$ $[2.13, 6.60]$ \\
Governance or rights & $-1.39$ $[-2.85, 0.07]$ & $-0.59$ $[-3.75, 2.57]$ \\
Benefit terms & $2.87$ $[1.42, 4.32]$ & $1.13$ $[-1.87, 4.13]$ \\
Concern language & $1.24$ $[0.24, 2.24]$ & $1.14$ $[-1.28, 3.56]$ \\
Safeguard terms & $3.28$ $[1.83, 4.72]$ & $1.40$ $[-1.99, 4.79]$ \\
}
\nt{All columns adjust for quadratic log length and cluster by interview. The balanced model retains 16,389 replies and 2,421 interviews. The second uses 1,454 replies in 648 varying interview--question groups from 633 interviews. Differences are in points with nominal 95\% intervals.}

In 2,110 interviews only one reply contains an advanced term. In the first column each interview receives unit weight divided equally between its two reply types and then equally across replies of each type. Interview means are weighted as well. The second column uses equal reply weights and absorbs a separate intercept for each interview--question combination, retaining only groups with both kinds of reply. It compares a speaker's answers under one main prompt, often including a follow-up. The change in sample prevents attributing a change in coefficient to the extra fixed effects alone.

\capline{Table S17}{Other specifications for the within-interview comparison}
\tbl[9.0]{lrrr}{Theme & Interview only & Full model & 10--200 words}{
Safety or alignment & $11.3$ $[9.8, 12.7]$ & $5.7$ $[4.3, 7.1]$ & $6.3$ $[4.8, 7.8]$ \\
Control or decisions & $4.6$ $[3.4, 5.9]$ & $2.4$ $[1.1, 3.7]$ & $2.4$ $[1.0, 3.7]$ \\
Existential or catastrophic risk & $4.3$ $[3.4, 5.2]$ & $3.0$ $[2.1, 3.9]$ & $2.7$ $[1.7, 3.6]$ \\
Governance or rights & $4.2$ $[2.8, 5.6]$ & $-1.1$ $[-2.5, 0.4]$ & $-1.0$ $[-2.6, 0.5]$ \\
Benefit terms & $7.6$ $[6.2, 9.0]$ & $3.4$ $[2.0, 4.8]$ & $3.0$ $[1.5, 4.6]$ \\
Concern language & $0.6$ $[-0.3, 1.4]$ & $0.8$ $[-0.1, 1.7]$ & $0.9$ $[-0.1, 1.9]$ \\
Safeguard terms & $9.0$ $[7.6, 10.4]$ & $3.8$ $[2.4, 5.3]$ & $4.3$ $[2.7, 5.9]$ \\
}
\nt{The final specification retains 11,931 replies from 2,069 interviews with within-interview variation after the length restriction. The original seven-test Holm family for the full model retains safety, control, catastrophe, benefits and the combined safeguard measure at .05.}

Safety includes \emph{safe} and alignment terms. Control includes decisions, agency and judgment. Risk includes extinction and catastrophic language. Governance covers political institutions, regulation and rights. Benefit terms include the broad verb \emph{solve}. Within-reply concern is lexical. The interview-level worry indicator filters selected denials. Among 457 interviews with unintended-harm terms, 47 have worry in that same reply and five of those have an advanced term anywhere later. The measures establish neither the object nor the intensity of concern.

\sectionbreakhint
\phantomsection\addcontentsline{toc}{section}{L   Estimation and reproducibility}
\section*{L\quad Estimation and reproducibility}
\heading{Adjustment and uncertainty}
The first answer about recent use is matched to information, content, coding and automation vocabulary. Multiple matches, unmatched replies and absent replies have separate categories before pooling. Country groups below 100 English records are combined initially. Regressions pool country cells below 25 and task cells below ten within the estimating sample. If a pooled group is still too small, the smallest remaining group joins it. The disclosure and standardized logit models use a country threshold of 100. The country field indicates the location associated with the interview.

Length uses $\log(1+\mathrm{words})$ and its square, centered before squaring for the interview regressions. For HC3 uncertainty, each residual is divided by one minus the corresponding diagonal of the hat matrix before forming the sandwich covariance. Linear contrasts use the covariance among the terms being compared. The weighted analysis conditions on the estimated weights. Conditional intervals omit uncertainty from variable construction, the training of the text models and selection of specifications.

\heading{Exploration and multiple comparisons}
The five original Holm families cover eight frequency outcomes (S2a), two within-prompt label contrasts (Q5 and Q6), 64 joint coefficients (S5), 21 estimates for new mentions (S14) and seven full reply models (S17). Holm correction accounts for multiplicity within each family. It cannot account for the choice of family, measures or follow-up analyses. The Q5 review-label comparison has $p=.00855$ and adjusted $p=.05132$. For the action minus fact contrast on the important-decisions tag, the lower nominal limit is $-0.0011$ points, before rounding. Small subgroup interaction analyses remain in the aggregate files.

\heading{Materials}
The archive includes a source checksum, coding rules, estimation scripts, figure and table code, and aggregate outputs. The public source is available through the \href{https://institute.anthropic.com/your-thoughts-on-ai/download/}{original download page}. The \href{https://institute.anthropic.com/your-thoughts-on-ai/about/}{study documentation} gives the questions, selection process and provider classification procedures. The code constructs indicators locally without new generative model calls. No transcript, identifying key, participant excerpt or trained vocabulary is distributed. Computational checks reproduce an operational definition. No independent human coding was performed for this analysis.

\clearpage
\linespread{1.00}\fontsize{10.75}{13.0}\selectfont
\setlength{\parskip}{2pt}
\setlength{\abovedisplayskip}{6pt}\setlength{\belowdisplayskip}{6pt}
\phantomsection\addcontentsline{toc}{section}{M   Delegation and estimation}
\section*{M\quad Delegation and estimation}
\heading{When does a human check make using AI worthwhile?}
Consider a single task. Let $b$ be the benefit of using AI before errors, $\ell$ the expected loss if it acts alone, $c$ the cost of a check, and $s$ the share of loss that the check prevents. Assume $b,\ell,c\geq0$ and $0\leq s\leq1$. Relative to doing the task without AI, the three payoffs are
\begin{equation}
 U_{H}=0,\qquad U_{A}=b-\ell,\qquad U_{R}=b-(1-s)\ell-c.
\end{equation}
The subscripts denote human work alone, independent AI action and AI action with review. Review improves on independent action by $s\ell-c$. Adding the option of review turns strict rejection of AI into strict adoption exactly when
\begin{equation}
 (1-s)\ell+c<b<\ell .
\end{equation}
The right inequality makes independent action worse than doing the work oneself. The left makes reviewed action better. The range of benefits satisfying both has width $\max\{s\ell-c,0\}$. At either boundary a tie matters.

For the teacher in Section 2 of the article, all values are measured in minutes per assignment. Setting $b=8$, $\ell=10$, $c=1$ and $s=1/2$ gives $U_A=-2$ and $U_R=2$. If review prevents only one fifth of the loss, $U_R=-1$. A higher benefit $b$ raises both AI payoffs equally. A higher expected loss makes review more attractive relative to independent action when $s>0$, even as both payoffs fall or stay constant. The interviews provide no estimates of these quantities.

\heading{How the two themes are compared}
For each outcome $Y$ we estimate a linear regression with occasional reports as the reference group,
\begin{equation}
Y_i=\alpha+\beta_D D_i+\beta_F F_i+\gamma^\prime X_i+\varepsilon_i .
\end{equation}
Here $D_i$ indicates daily wording and $F_i$ frequent wording. The controls $X_i$ include country groups, the kind of task in the first answer and a quadratic in centered log early word count. Longer answers offer more chances to match a rule. In 46,074 interviews the first reply matches none of the task categories, and in 470 the reply itself is unavailable. Task choice may also depend on use. Section C varies these controls.

The main comparison uses two outcomes from a single prompt. Write $W$ for the wider-use indicator and $S$ for the supporting-role indicator. Their difference is $+1$ for wider use alone, $-1$ for a supporting role alone and zero for both or neither. With the same interviews and controls, ordinary least squares gives
\begin{equation}
 \widehat{\beta}_D(W-S)=\widehat{\beta}_D(W)-\widehat{\beta}_D(S).
\end{equation}
We multiply by 100 to express differences in percentage points. Table S18 gives the counts for all four outcomes.

We fit the difference directly so that its uncertainty reflects the covariance of both estimates. For two predictors, we compare their coefficients within a single regression. Nominal 95\% HC3 intervals assume independent interviews and condition on the fitted text models. They omit selection, shared wording and coding error (Section L).

\clearpage
\phantomsection\addcontentsline{toc}{section}{N   Wider use and assistance in the same interviews}
\section*{N\quad Wider use and assistance in the same interviews}
Figure 1 counts an answer that mentions both ideas once for each idea. Among occasional users, for instance, the rates are $(25+7)/243$ for wider use and $(75+7)/243$ for assistance.

\begin{exhibit}
\capline{Table S18}{What kind of change did participants describe?}
\tbl[9.05]{lrrrrr}{Q6 labels & Occasional & Frequent & Daily & Adj. gap & 95\% interval}{
Wider use only & 25 (10.3) & 385 (17.9) & 328 (22.0) & $12.34$ & $[7.81, 16.87]$ \\
Supporting role only & 75 (30.9) & 436 (20.3) & 245 (16.4) & $-14.25$ & $[-20.45, -8.04]$ \\
Both & 7 (2.9) & 89 (4.1) & 50 (3.4) & $0.20$ & $[-2.14, 2.54]$ \\
Neither & 136 (56.0) & 1,240 (57.7) & 868 (58.2) & $1.71$ & $[-5.15, 8.57]$ \\
Either or both & 107 (44.0) & 910 (42.3) & 623 (41.8) & $-1.71$ & $[-8.57, 5.15]$ \\
}
\nt{Counts with column percentages. Denominators are 243, 2,150 and 1,491, respectively. The first four rows partition the 3,884 interviews with a frequency report and a Q6 list. The last row combines the first three. Adjusted gaps compare daily with occasional accounts in percentage points. \emph{Only} refers to this pair of labels.}
\end{exhibit}

\heading{What the differences in Figure S1 mean}
Before adjustment, the share discussing wider use minus the share discussing assistance is $(25-75)/243$, or $-20.6$ points, among occasional users and $(328-245)/1{,}491$, or $+5.6$ points, among daily users. Using the unrounded proportions, the difference between groups is 26.1 points. After adjustment, this difference is 26.59 points in the 3,884 interviews. The same rounded estimate applies to the 3,883 interviews with usable text. It is a difference between two differences. It cannot be interpreted as the percentage willing to delegate a decision.

\paperfigure{S1}{How the estimated difference varies with the measure}{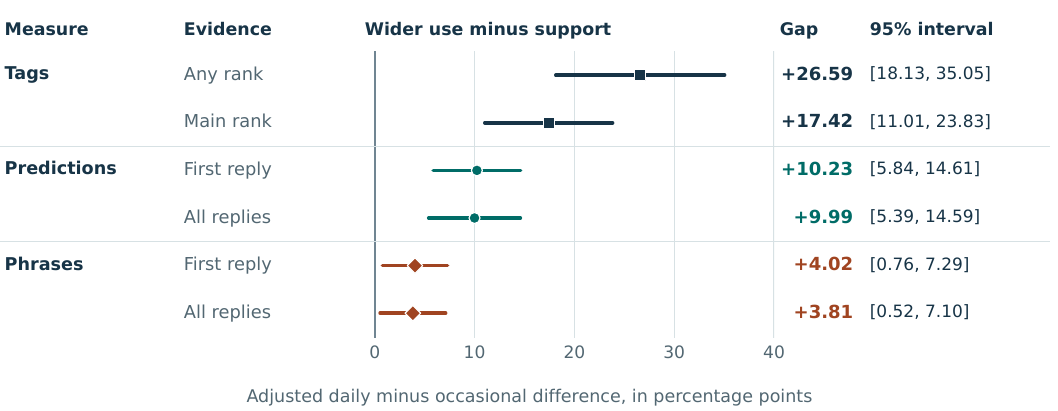}{All rows use the same 3,883 interviews. Each row gives the daily minus occasional difference for wider use less the corresponding difference for assistance. Any rank includes all themes identified by Anthropic. Main rank uses the primary theme. Predictions use estimated probabilities and phrases use dictionary matches. First replies precede follow-ups. The intervals are nominal 95\% intervals. OpenAI ChatGPT (GPT-6.3 Astra, Max effort) assisted with the Python code used to draw this figure in Matplotlib.}

We trained the first-reply models on 78,875 other answers. Of the 902 interviews tagged for assistance, 129 matched the phrase rule. The first and last rows differ by 22.77 points $[14.21,31.33]$ before rounding. Context, coverage and the tendency of predicted scores to be less extreme than binary outcomes can all contribute to this difference.

\clearpage
\phantomsection\addcontentsline{toc}{section}{O   Reservations and human control}
\section*{O\quad Reservations and human control}
Table S19 compares definitions of reservations (Q5) and control (Q7). The last two rows compare desired changes (Q6) and reasons for preserving a practice (Q7) within the same interviews.

\begin{exhibit}
\capline{Table S19}{Human review, human control and wider use}
\tbl[9.15]{lrrr}{Outcome & $N$ & Adj. gap & 95\% interval}{
Q5 list available & 4,153 & $-9.54$ & $[-14.68, -4.40]$ \\
Q5 review tag, given a list & 3,281 & $6.04$ & $[1.54, 10.54]$ \\
Q5 review tag, all reports & 4,153 & $3.77$ & $[0.06, 7.49]$ \\
Q5 acting alone, parent tag & 3,281 & $1.29$ & $[-5.05, 7.63]$ \\
Q5 important decisions tag & 3,281 & $-3.74$ & $[-8.52, 1.04]$ \\
Q5 review words, first reply & 3,281 & $-1.63$ & $[-5.26, 2.00]$ \\
Q5 review words, all replies & 3,281 & $-0.80$ & $[-5.00, 3.39]$ \\
Q5 explicit checks, all replies & 3,281 & $-1.03$ & $[-3.96, 1.91]$ \\
Q5 review tag minus review words & 3,281 & $6.84$ & $[0.99, 12.69]$ \\
Q7 control tag, given a list & 3,428 & $-0.71$ & $[-6.67, 5.26]$ \\
Q7 agency words, given a list & 3,423 & $1.39$ & $[-0.65, 3.43]$ \\
Wider use minus control, tags & 3,260 & $11.68$ & $[3.44, 19.93]$ \\
Supporting role minus control, tags & 3,260 & $-14.32$ & $[-23.62, -5.02]$ \\
}
\nt{Adjusted daily minus occasional differences in percentage points. Q5 wording rows require a Q5 list and text. The all-reports tag row counts observed tag incidence, including those without a list in its denominator. The final two rows compare Q6 and Q7 coefficients on the same interviews.}
\end{exhibit}

\heading{Reading the estimates}
Among the 3,281 interviews with Q5 classifications, only 104 of the 472 labeled as expressing a concern about action without review also contained a review phrase. Among all 4,153 interviews, the adjusted difference in the incidence of the recorded label is 3.77 percentage points. Since several reasons can account for a missing classification, including it in the denominator answers a different question from limiting the analysis to interviews with a list. Section D gives the corresponding bounds.

The models using only participant replies give a difference of 1.98 points for the initial reply and 3.03 for all Q5 replies (Table S7b). For Q7, the estimates for the control label and words indicating personal agency allow for differences in either direction. The two comparisons across questions in Table S19 depend on the provider labels. Section F gives the corresponding results based on participants' wording.

\heading{Dependence on how participants describe frequency}
Requiring a named object rather than accepting a pronoun alone gives adjusted daily minus occasional differences of $+15.69$ points for wider use and $-17.50$ for a supporting role. Requiring a frequency cue before the question about harm gives $+10.75$ and $-14.10$. Excluding the rule-development subset gives $+13.06$ and $-13.19$. The strict syntax rule leaves only 44 occasional reports before we require a Q6 list. Reweighting gives $+9.41$ and $-13.60$ points, with an effective sample of 158 occasional users in Q6 (Sections A--C).

\clearpage
\phantomsection\addcontentsline{toc}{section}{P   How specific are descriptions of checking?}
\section*{P\quad How specific are descriptions of checking?}
We replace frequency in equation (3) with the eight early indicators in Table S5. Broad checking includes first-person references to verification. General only covers the 438 matches relying solely on \emph{verify} or \emph{verified}. The narrow rule requires a more specific expression or object.

\begin{exhibit}
\capline{Table S20}{Checking language and later themes}
\tbl[8.9]{lrrr}{Early wording & Q7 control tag & Q7 agency words & Q5 important tag}{
Broad vs. rest & $9.9$ $[7.1, 12.8]$ & $4.9$ $[3.5, 6.3]$ & $7.5$ $[5.3, 9.8]$ \\
Narrow vs. rest & $5.6$ $[2.2, 9.0]$ & $1.2$ $[-0.1, 2.5]$ & $0.4$ $[-1.9, 2.7]$ \\
General only vs. neither & $17.3$ $[12.4, 22.2]$ & $11.8$ $[8.5, 15.1]$ & $20.6$ $[16.0, 25.1]$ \\
Narrow vs. neither & $5.7$ $[2.3, 9.1]$ & $1.2$ $[-0.1, 2.5]$ & $0.5$ $[-1.8, 2.8]$ \\
General only minus narrow & $11.6$ $[5.6, 17.5]$ & $10.6$ $[7.1, 14.1]$ & $20.1$ $[15.0, 25.1]$ \\
}
\nt{Adjusted differences in percentage points with 95\% intervals. Column sizes are 71,944, 92,627 and 69,422. The first two rows are separate regressions. The next two enter the mutually exclusive groups together with neither as the reference. The last row compares their coefficients directly. Important refers to reservations about delegating important decisions.}
\end{exhibit}

\paperfigure{S2}{How recurring wording affects the estimates for checking}{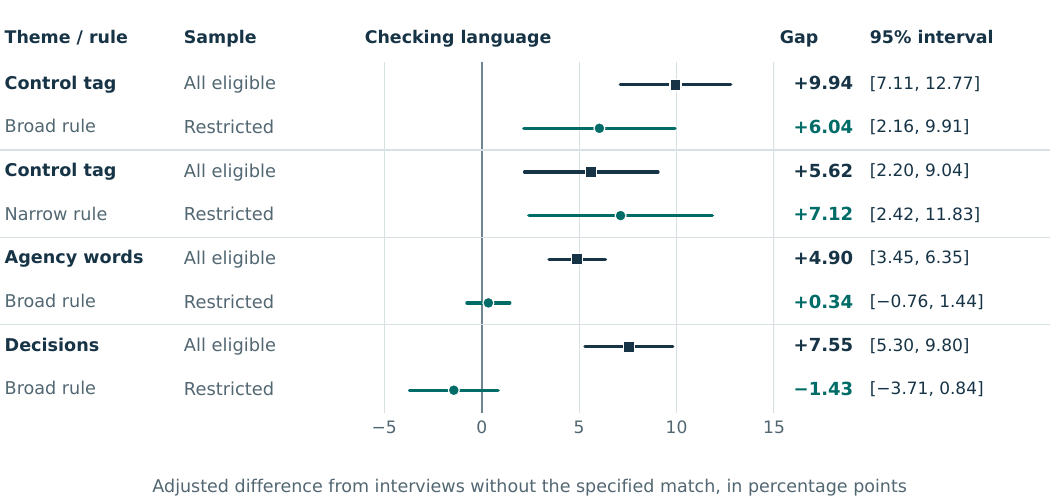}{The restricted sample excludes interviews sharing a sequence of eight consecutive tokens in early replies. The first two pairs of rows concern the Q7 control label. The next two pairs concern Q7 agency language and the Q5 important-decisions label. Intervals are nominal 95\% intervals. Table S11 reports sample sizes. OpenAI ChatGPT (GPT-6.3 Astra, Max effort) assisted with the Python code used to draw this figure in Matplotlib.}

Removing the 78 interviews sharing an eight-token sequence among checking replies reduces the broad estimate for the control label from 9.94 to 7.32 points. Applying the screen to all early replies removes 35,156 of 93,083 interviews. This favors shorter and less conventional responses. On 71,785 interviews with both a Q7 list and text, the narrower rule gives $+5.65$ points for the control label and $+1.36$ $[-0.25,2.97]$ for agency words. Section I examines other comparisons and exclusions.

\clearpage
\phantomsection\addcontentsline{toc}{section}{Q   Unwanted actions and factual errors}
\section*{Q\quad Unwanted actions and factual errors}
For the question about harm (Q4), we distinguish expressions referring to incorrect information or fabrication from those referring to acting beyond instructions, ignoring a request or damaging work. Of the 92,031 interviews with recognized Q4 text, 8,174 matched the first rule, 1,601 the second, and 177 both. We include both indicators in the same model to account for this overlap.

\begin{exhibit}
\capline{Table S21}{The kind of failure described and reservations about review}
\tbl[9.25]{lrrrr}{Q5 measure & Factual & Action & Difference & 95\% interval}{
Review tag & $0.58$ & $6.13$ & $5.54$ & $[3.24, 7.84]$ \\
Review words, first reply & $0.72$ & $2.95$ & $2.23$ & $[0.66, 3.80]$ \\
Review words, all replies & $1.46$ & $3.28$ & $1.82$ & $[-0.02, 3.67]$ \\
Explicit checks, all replies & $0.49$ & $3.45$ & $2.97$ & $[1.65, 4.29]$ \\
Review tag minus review words & $-0.88$ & $2.84$ & $3.72$ & $[1.03, 6.41]$ \\
}
\nt{All rows use the same 68,604 interviews with a Q4 reply, Q5 reply and Q5 list. Both Q4 indicators enter each model with the eight early indicators, baseline controls and a quadratic in log Q4 length. The difference is the action coefficient minus the factual coefficient in percentage points, computed before rounding. The last row uses all Q5 replies.}
\end{exhibit}

\heading{What the comparison tells us}
The difference between the two coefficients in the first row is 5.54 percentage points. It exceeds the corresponding difference for later worry language by 4.79 points $[1.42,8.16]$. Requiring both the event wording and a first-person reference in the initial Q4 reply gives 5.97 points $[3.02,8.92]$ for the review label. Under the broad exclusion of recurring language, the difference for the label is 6.52 points, while the difference for review words is $-0.86$ $[-3.01,1.30]$ (Table S11). Sections H and I give additional checks.

\heading{How to reproduce the displays}
Run the display program described in the replication archive using the supplied tables or the corresponding estimates reconstructed from Anthropic's version 1 release. Figure 1 uses the joint distribution of wider use and assistance in the 3,884 interviews with both a frequency report and a Q6 list. Figures S1 and S2 use the paired estimates, predictions and repeated-language checks. The code builds all three figures from aggregate results. No participant text is required to redraw them.\par

\clearpage
\phantomsection\addcontentsline{toc}{section}{R   Wider use, review and control in the same interview}
\section*{R\quad Wider use, review and control in the same interview}
The main article asks how often an interview in which the participant discussed wider use of AI also contained a reservation about AI acting without review or a reference to human control. To answer this question, we cross-tabulate Anthropic's classifications of the same participant's answers to different questions. These are exploratory counts. They involve no new classification or regression.

\begin{exhibit}
\capline{Table S22}{Which ideas came up in the same interview?}
\tbl[9.35]{llrrr}{Theme & AI use & Interviews & Wider use mentioned & Other answers}{
Review & Occasional & 200 & 2/25 (8.0) & 16/175 (9.1) \\
Review & Frequent & 1,773 & 51/360 (14.2) & 194/1,413 (13.7) \\
Review & Daily & 1,115 & 53/261 (20.3) & 138/854 (16.2) \\
Control & Occasional & 212 & 5/26 (19.2) & 42/186 (22.6) \\
Control & Frequent & 1,822 & 83/363 (22.9) & 321/1,459 (22.0) \\
Control & Daily & 1,226 & 59/283 (20.8) & 198/943 (21.0) \\
}
\nt{The entries in the last two columns give the number of interviews with the theme in the first column, the total in that subgroup and the percentage in parentheses. The first three rows require classifications for both reservations (Q5) and desired changes (Q6). The last three require classifications for both desired changes (Q6) and preservation (Q7). The final column includes Q6 answers for which Anthropic identified other themes but did not identify wider use.}
\end{exhibit}

\heading{An example}
Of 1,226 daily users with classifications for both Q6 and Q7, 283 discussed expanding the use of AI and 943 did not. Anthropic identified human control as a reason to preserve a practice in 59 of the first set of interviews and 198 of the second. The two percentages in the last row are therefore $100(59/283)$ and $100(198/943)$. The 59 are also 4.8\% of all 1,226 interviews in that row.

\heading{What the denominators mean}
Of the 378 daily users whose Q6 answer included wider use, 261 also had a Q5 classification and 283 had a Q7 classification. We do not count a missing list as an answer that omitted the theme. The two sets of interviews overlap. Some participants could therefore contribute to both the count of 53 and the count of 59. The two numbers cannot be added to obtain a count of different individuals.

\heading{Interpretation}
Review refers to reservations about AI acting without review. Control refers to human control as a reason to preserve a practice. The same participant can bring up wider use and either concern without discussing the same application. The absence of either theme reveals no position on an issue that did not come up. The small number of occasional users who mentioned wider use also warrants caution in comparing the percentages across groups.

\heading{Replication}
The display program reads \texttt{cells.csv}, restricts the predictor to reported frequency and pairs \texttt{tag\_wider} with \texttt{tag\_no\_review} or \texttt{tag\_control}. The numerator for the fourth column is the cell in which both variables equal one. Its denominator sums the two cells with \texttt{tag\_wider} equal to one. The final column makes the same calculation when \texttt{tag\_wider} equals zero.
\end{document}